\documentclass[11pt,onecolumn,english,amsart,preprintnumbers,amsmath,amssymb,floatfix,nofootinbib]{revtex4}
\usepackage[section]{placeins}
\usepackage{tikz,xcolor}
\usepackage[colorlinks = true,
linkcolor = red,
urlcolor  = blue,
citecolor = red,
anchorcolor = blue]{hyperref}

\definecolor{lime}{HTML}{A6CE39}
\DeclareRobustCommand{\orcidicon}{%
	\begin{tikzpicture}
	\draw[lime, fill=lime] (0,0)
	circle [radius=0.16]
	node[white] {{\fontfamily{qag}\selectfont \tiny ID}};
	\draw[white, fill=white] (-0.0625,0.095)
	circle [radius=0.007];
	\end{tikzpicture}
	\hspace{-2mm}
}

\usepackage{tikz,xcolor}
\definecolor{orcidgreen}{HTML}{A6CE39}
\DeclareRobustCommand{\orcidicon}{%
	\begin{tikzpicture}
		\draw[orcidgreen, fill=orcidgreen] (0,0) circle[radius=0.16] node[white]{\fontfamily{qag}\selectfont\tiny iD};
	\end{tikzpicture}%
}

\usepackage[toc,page]{appendix}
\usepackage{epsfig}
\usepackage{graphics}
\usepackage{latexsym}
\usepackage{amsmath}
\usepackage{amssymb}
\usepackage{rotating}
\usepackage{subfigure}
\usepackage{bm}
\usepackage{color}
\usepackage{ulem}
\usepackage{booktabs}
\usepackage{siunitx}
\begin{document}
	
	
	\title { QED-Improved Polarized Parton Distributions of the Proton in the Valon Framework
	}
	
	\author{ Fahimeh Hazrati$^{1}$ \href{https://orcid.org/0009-0004-6061-0756}{\orcidicon} }
	\email{fahime.hazrati133@gmail.com}
	
	\author { Fatemeh Taghavi-Shahri$^{1}$ \href{https://orcid.org/0000-0002-7242-5564}{\orcidicon} }
	\email{taghavishahri@um.ac.ir  ( Corresponding Author)} 
	
	\author { Marzieh Mottaghizadeh$^{1}$ \href{https://orcid.org/0000-0001-6803-2533}{\orcidicon} }
	\email{m_mottaghizadeh@yahoo.com}
	
	\author { Zahra Alizadeh Yazdi$^{1}$ \href{https://orcid.org/0009-0003-2581-7631}{\orcidicon} }
	\email{zahralizadeh.y@gmail.com}
	
	\affiliation {
		$^{(1)}$Department of Physics, Faculty of Science,
		Ferdowsi University of Mashhad,
		Mashhad, Iran        \\
	}
	
	\date{\today}
	
	%
	%
	\begin{abstract}\label{abstract}

		In this paper, we calculate the polarized parton distributions (PPDFs) of the proton within the framework of the valon model, incorporating QED corrections. To this end, we employ  solutions of the DGLAP evolution equations in Mellin $N$-space at ${\cal O}(\alpha)$ in QED and ${\cal O}(\alpha_s^2)$ in QCD. We also investigate the impact of the corresponding QED contributions on the polarized proton structure function $g_1^p(x,Q^2)$. Our results are  consistent with the  phenomenological model recently proposed by Florian \textbf{[Eur. Phys. J. C 83, no. 8, 695 (2023)]} too. The findings of this study indicate that the valon model provides acceptable predictions for the polarized parton distribution functions (PPDFs) and polarized proton structure function over a broad range of energy scales. 
	\end{abstract}

	\pacs{12.38.Bx, 12.39.-x, 14.65.Bt}
	
	\maketitle
	
	\tableofcontents{}

	%
	\section{Introduction}\label{sec:Introduction}

    Why do quarks carry so little of the proton's spin? More than thirty years after EMC, this question is still unsolved. In 1988, EMC measured that quarks account for only 30\% of the proton spin. This 'proton spin crisis' triggered decades of experiments and calculations trying to pin down where the rest of the spin comes from \cite{Ashman:1987hv, Ashman:1989ig, Adolph:2015saz, Alekseev:2007vi, Alekseev:2009ab, Adolph:2012vj, Adolph:2012ca, Airapetian:2004zf, Airapetian:2006vy, Airapetian:2010ac, Adare:2008qb, Adare:2008aa, Adare:2014hsq, Adare:2010cc, Adare:2010xa, Adamczyk:2013yvv, Adamczyk:2012qj, Adamczyk:2014ozi, Aggarwal:2010vc, Adamczyk:2014xyw}.\\
    Polarized PDFs are the non-perturbative input every polarized-scattering calculation needs: they give the momentum carried by polarized quarks, antiquarks and, gluons. 
	Global QCD fits have improved the polarized PDFs a lot over the last twenty years. Several groups have produced NLO and, more recently, NNLO fits, each tightening the uncertainties \cite{Bluemlein:2002be,Gluck:2000dy, Leader:2005ci,Leader:2006xc,Nocera:2014gqa,deFlorian:2005mw,Goto:1999by,Hirai:2008aj,deFlorian:2008mr,deFlorian:2009vb,Cruz-Martinez:2025ahf,Taghavi-Shahri:2016idw}.\\
	In parallel with these purely QCD developments, the QED corrections have begun to matter for precision work, which scale as $\alpha \sim \alpha_s^2$, are numerically comparable to NNLO QCD corrections and are about as large as the NNLO  precision phenomenology. While the unpolarized QED splitting functions and evolution equations have been studied extensively~\cite{Arbuzov:2022fmv,Cridge:2021pxm,Mottaghizadeh:2017nxc,Ghaffarian:2025zeg,Manohar:2016nzj,Manohar:2017eqh}, the polarized case has received  less attention. Florian and Conte~\cite{deFlorian:2023zkc}  recently derived the full set of leading-order  QED polarized splitting functions for the first time. By solving the DGLAP evolution equations ~\cite{Altarelli:1977zs,Dokshitzer:1977sg,Gribov:1972ri,Lipatov:1974qm} in Mellin $N$-space at $\mathcal{O}(\alpha)$ in QED and $\mathcal{O}(\alpha_s^2)$ in QCD, they quantified the impact of QED corrections on polarized parton distributions and  the spin structure function $g_1^p(x,Q^2)$. Their phenomenological analysis, based on three different scenarios for the unknown polarized photon distribution, revealed that QED effects modify both the PPDFs and $g_1^p(x,Q^2)$ at the few-percent level-an effect comparable to the anticipated precision of future EIC measurements.\\
	Despite these advances, all existing global analyses of polarized PDFs, whether at NLO or NNLO, rely on phenomenological parametrizations of the input distributions at a low reference scale. An alternative and complementary approach is provided by the valon model~\cite{Hwa:1979bx,Hwa:1994uha,Hwa:2002mv}, in which the proton is considered as a bound state of three valence-like constituents, referred to as valons,that themselves carry the parton distributions. In this framework, the parton distributions at any scale are obtained by convoluting the valon distribution in the proton with the parton distributions inside a valon, the latter being determined by QCD evolution from a constituent quark scale. The valon model has been successfully applied to unpolarized parton distributions~\cite{Arash:2003ci,Arash:2003js,Arash:2003eh} and to the polarized case~\cite{Arash:2007wn,AlizadehYazdi:2014dug}, yielding predictions that agree well with experimental data across a wide range of scales. An important advantage of the valon model is its predictive power in kinematic regions where no experimental data exist, as it is grounded in the QCD evolution equations starting from a physically motivated initial scale.\\
	In this paper, we extend the valon model to incorporate QED corrections into the evolution of polarized parton distributions. To this end, we employ the  solutions of the DGLAP evolution equations in Mellin $N$-space at $\mathcal{O}(\alpha)$ in QED and $\mathcal{O}(\alpha_s^2)$ in QCD following the methodology developed in~\cite{deFlorian:2023zkc} for the singlet and non-singlet sectors. The polarized photon distribution, which enters for the first time when QED effects are included, is treated within the valon framework by relating it to the quark distributions via the same valon convolution. We then compute the polarized proton structure function $g_1^p(x,Q^2)$ at leading order in QED and next-to-leading order in QCD, and compare our results with those obtained in ~\cite{deFlorian:2023zkc}. It should be mentained that while the QED$\otimes$QCD evolution framework and the polarized QED splitting functions are taken from this refrence, the novel element of this work is the implementation of this framework within the valon model, which provides a physically motivated initial condition at a constituent-quark scale. This allows predictions in kinematic regions where global-fit-based parametrizations have no constraints, and provides an independent test of the stability of the QED effects reported in ~\cite{deFlorian:2023zkc} against the choice of non-perturbative input.\\
	The remainder of this paper is organized as follows. Section.~\ref{Theoretical}, is theoretical framework. It briefly  reviews the treatment of QED corrections in the DGLAP evolution equations and their solutions in Mellin $N$-space. It also reviews the valon model and its extension to the polarized case. Section.~\ref{results} presents our numerical results for the polarized parton distributions and the structure function $g_1^p(x,Q^2)$, including comparisons with experimental data and phenomenological models. Finally, Section.~\ref{Summary} contains our conclusions and an outlook on future applications.
	%
	\section{Theoretical Framework}\label{Theoretical}
	We  now specify the theory settings used for calculating the PPDFs with QED corrections in the valon model presented in this work. 
	We will restrict ourselves to a brief summary of the theoretical framework relevant for solving the DGLAP QED$\otimes$QCD evolution equations closely following Ref.~\cite{deFlorian:2023zkc}.\\
	We begin by writing the general evolution equations for the gluon, photon, and quark distributions. As presented in ~\cite{deFlorian:2023zkc}, to simplify the notation, we present them in the unpolarized form; the polarized case is recovered by replacing each distribution and splitting function with its polarized counterpart, i.e., by inserting a $\Delta$ prefix in all the expressions below.\\
	The evolution with respect to $t = \ln Q^2$ (where $Q$ is the factorization scale) is given by
	\begin{align}
		\frac{dg}{dt} &= \sum_{j=1}^{n_f} P_{g q_j} \otimes q_j + \sum_{j=1}^{n_f} P_{g \bar{q}_j} \otimes \bar{q}_j + P_{gg} \otimes g + P_{g\gamma} \otimes \gamma \, , \label{eq:DGLAP_g} \\
		\frac{d\gamma}{dt} &= \sum_{j=1}^{n_f} P_{\gamma q_j} \otimes q_j + \sum_{j=1}^{n_f} P_{\gamma \bar{q}_j} \otimes \bar{q}_j + P_{\gamma g} \otimes g + P_{\gamma\gamma} \otimes \gamma \, , \label{eq:DGLAP_gamma} \\
		\frac{dq_i}{dt} &= \sum_{j=1}^{n_f} P_{q_i q_j} \otimes q_j + \sum_{j=1}^{n_f} P_{q_i \bar{q}_j} \otimes \bar{q}_j + P_{q_i g} \otimes g + P_{q_i \gamma} \otimes \gamma \, , \label{eq:DGLAP_q}
	\end{align}
	where $n_f$ denotes the number of active fermion flavors, and $P_{ij}$ are the Altarelli- Parisi splitting functions in the spacelike region. The corresponding evolution equations for antiquarks are obtained by applying charge conjugation.
	
	In the above expressions, the symbol $\otimes$ denotes the standard convolution in Bjorken $x$-space,
	\begin{equation}
		(f \otimes g)(x) = \int_x^1 \frac{dy}{y} \, f\!\left(\frac{x}{y}\right) g(y) \, .
		\label{eq:convolution}
	\end{equation}

	The QED$\otimes$QCD coupled DGLAP evolution equations for polarized parton distribution functions (PPDFs) in the Mellin space provide the foundation for our analysis within the valon model. Following the approach of Ref.~\cite{deFlorian:2023zkc}, we also work in Mellin \(N\)-space where convolutions simplify coverted to ordinary products, enabling analytical solutions.
	The Mellin transform of a function \(a(x)\) and its inverse are defined as
	\begin{equation}
		a(N) = \int_0^1 dx \, x^{N-1} a(x),
		\label{eq:Mellin_transform}
	\end{equation}
	\begin{equation}
		a(x) = \frac{1}{2\pi i} \int_{C_N} dN \, x^{-N} a(N),
		\label{eq:inverse_Mellin}
	\end{equation}
	where the contour \(C_N\) lies to the right of all singularities of \(a(N)\). In this space, the convolution becomes a product
	\begin{equation}
		(a \otimes b)(N) = a(N) \, b(N),
		\label{eq:convolution}
	\end{equation}
	which greatly simplifies the evolution equations.
	In the next parts, we briefly review the solutions of the QCD DGLAP Evolution equations and also the QED$\otimes$QCD  DGLAP evolution equations and for more detail please follow   ~\cite{Lampe:1998eu,deFlorian:2023zkc}.
	
	\subsection{ Review for the solutions of the DGLAP evolution equations in QCD}

	In pure QCD, the splitting functions are expanded perturbatively as
	\begin{equation}
		\Delta P_{ij}(N,\alpha_s) = \frac{\alpha_s}{2\pi} \, \Delta P_{ij}^{(1,0)}(N) + \left(\frac{\alpha_s}{2\pi}\right)^2 \Delta P_{ij}^{(2,0)}(N) + \mathcal{O}(\alpha_s^3),
		\label{eq:QCD_splitting_expansion}
	\end{equation}
	where \( \Delta P_{ij}^{(1,0)} \) are the leading-order (LO) and \( \Delta P_{ij}^{(2,0)} \) the next-to-leading-order (NLO) polarized splitting functions.
	For non-singlet combinations, the evolution equation decouples:
	\begin{equation}
		\begin{split}
			\frac{d \Delta f_{\rm NS}(N,t)}{dt} &= \left( \frac{\alpha_s}{2\pi} \Delta P_{\rm NS}^{(1,0)}(N) \right. \\
			&\quad \left. + \left(\frac{\alpha_s}{2\pi}\right)^2 \Delta P_{\rm NS}^{(2,0)}(N) \right) \Delta f_{\rm NS}(N,t).
		\end{split}
		\label{eq:NS_DGLAP_QCD}
	\end{equation}
	The solution, valid up to NLO, is given by ~\cite{Lampe:1998eu},
	\begin{multline}
		\Delta f_{\rm NS}(N,Q^2) = \left( \frac{\alpha_s(Q^2)}{\alpha_s(Q_0^2)} \right)^{-\frac{2}{\beta_0} \Delta P_{\rm NS}^{(1,0)}(N)} 
		\times \Bigg[ 1 - \frac{\alpha_s(Q^2)-\alpha_s(Q_0^2)}{2\pi\beta_0} \left( \Delta P_{\rm NS}^{(2,0)}(N) - \frac{\beta_1}{2\beta_0} \Delta P_{\rm NS}^{(1,0)}(N) \right) \Bigg] \\
		\times \Delta f_{\rm NS}(N,Q_0^2),
		\label{eq:NS_solution_QCD}
	\end{multline}
	with \( \beta_0 = \frac{11N_C-4n_fT_R}{3} \) and \( \beta_1 \) the NLO QCD beta-function coefficient.\\
	For the singlet sector, we define the vector
	\begin{equation}
		\vec{\Delta f}^{\rm S} = \begin{pmatrix} \Delta\Sigma \\ \Delta g \end{pmatrix}, \qquad \Delta\Sigma = \sum_{q=1}^{n_f} (\Delta q + \Delta \bar{q}),
		\label{eq:singlet_vector_QCD}
	\end{equation}
	and the evolution becomes matrix-valued:

\begin{equation}
    \begin{split}
        \frac{d}{dt} \begin{pmatrix} \Delta\Sigma(N,t) \\  \Delta g(N,t) \end{pmatrix}{}=
        & \left[ \frac{\alpha_s}{2\pi} \Delta\hat{P}^{(0)}(N) + \left(\frac{\alpha_s}{2\pi}\right)^2 \Delta\hat{P}^{(1)}(N) \right] \\
        & \quad \times  \begin{pmatrix} \Delta\Sigma(N,t) \\  \Delta g(N,t) \end{pmatrix},
    \end{split}
    \label{eq:singlet_DGLAP_QCD}
\end{equation}

	where \( \Delta\hat{P}^{(k)} \) are \( 2\times2 \) matrices of splitting functions. The solution is expressed in terms of the eigenvalues and projectors of \( \Delta\hat{P}^{(0)} \)~\cite{Lampe:1998eu}.

	\subsection{ Review for the solutions of the DGLAP evolution equations in 
		QED$\otimes$QCD }

	When QED corrections are included, the splitting functions receive additional contributions proportional to the fine-structure constant \( \alpha \). The expansion becomes
	
	\begin{equation}
		\Delta P_{ij} = \frac{\alpha_s}{2\pi} \Delta P_{ij}^{(1,0)} + \left(\frac{\alpha_s}{2\pi}\right)^2 \Delta P_{ij}^{(2,0)} + \frac{\alpha}{2\pi} \Delta P_{ij}^{(0,1)} + \mathcal{O}(\alpha_s^3, \alpha^2, \alpha_s\alpha),
		\label{eq:QCDQED_splitting_expansion}
	\end{equation}
	
	where \( \Delta P_{ij}^{(0,1)} \) are the LO polarized QED splitting functions. The running couplings that used in this analysis  are given by
	
\begin{eqnarray}
\alpha_s(Q^{2}) & =\frac{1}{\beta_{0}^{(\alpha_s)}log(\frac{Q^{2}}{\Lambda_{QCD}^{2}})}(1-\frac{\beta_{1}^{(\alpha_s^2)}}{\beta_{0}^{(\alpha_s)^{2}}}\frac{log(log(\frac{Q^{2}}{\Lambda_{QCD}^{2}}))}{log(\frac{Q^{2}}{\Lambda_{QCD}^{2}})})\label{eq:9}
\end{eqnarray}

\begin{eqnarray}
\alpha(Q^{2}) & =\frac{a(\mu^{2})}{1+\beta_{0}^{(\alpha)}a(\mu^{2})log(\frac{Q^{2}}{\mu^{2}})}\label{eq:10}
\end{eqnarray}
where, $\beta_{0}^{(\alpha_s)}=\frac{1}{3}(33-2n_{f})$ and $\beta_{1}=102-\frac{38}{3}n_{f}$.
\\The lowest-order QED beta function is
\begin{equation}
\beta_{0}^{(\alpha)}=-\frac{4}{3}(n_{l}+N_{c}\sum_f e_f^2)
\end{equation}

where, $e_f$ is the relative electric charge of the quarks and
$N_{c}$ denotes the multiplicity due to color degrees of freedom,
i.e.,$N_{c}=3$ for quarks. The $n_{l}$ parameter is the number of active lepton flavour which is zero in our calculations.
Explicitly, the polarized LO QED kernels are ~\cite{deFlorian:2023zkc}
	
	\begin{equation}
		\begin{aligned}
			\Delta P_{qq}^{(0,1)}(x) &= 2e_q^2 \left[ \frac{1+x^2}{(1-x)_+} + \frac{3}{2}\delta(1-x) \right], \\
			\Delta P_{q\gamma}^{(0,1)}(x) &= N_C e_q^2 (4x-2), \\
			\Delta P_{\gamma q}^{(0,1)}(x) &= e_q^2 (4-2x), \\
			\Delta P_{\gamma\gamma}^{(0,1)}(x) &= -\frac{4}{3}\left( \sum_f e_f^2 \right) \delta(1-x),
		\end{aligned}
		\label{eq:QED_kernels}
	\end{equation}
	where
	
	\begin{equation}
    \sum_f e_f^2 =N_C \sum_{q}^{n_f} e_q^2+\sum_{l}^{n_L} e_l^2 .
    \end{equation}
with $n_f$ and $n_L$ the number of quark and lepton flavours,
respectively. Because we work with five quark flavors, this coefficient gives us the value 33/9.\\
	
The plus-prescription in Eq. (17) is defined as
	
	\begin{equation}
		\int_0^1 dx \frac{f(x)}{(1-x)_+} = \int_0^1 dx \frac{f(x)-f(1)}{1-x}.
		\label{eq:plus_prescription}
	\end{equation}
	
 Now, the Mellin transforms of these splitting functions become
	\begin{equation}
		\begin{split}
			\Delta p_{qq}^{01} &= 2\left(-\frac{1 + 2n}{n + n^2} - 2\left(\gamma + \psi^{(0)}(n)\right) + \frac{3}{2}\right) \\
			\Delta p_{q\gamma}^{01} &= n_c \cdot 2\left(\frac{-1 + n}{n(1 + n)}\right) \\
			\Delta p_{\gamma q}^{01} &= \frac{4 + 2n}{n + n^2} \\
			\Delta p_{\gamma\gamma}^{01} &= -\frac{4}{3} \cdot \frac{33}{9}
		\end{split}
	\end{equation}

	In the presence of QED, the singlet sector must be extended to include the polarized photon distribution \( \Delta\gamma(x,t) \). The new singlet vector is
	
	\begin{equation}
		\vec{\Delta f}^{\rm S} = \begin{pmatrix} \Delta_{UD} \\ \Delta\Sigma \\ \Delta g \\ \Delta\gamma \end{pmatrix},
		\label{eq:singlet_vector_QED}
	\end{equation}
	where \( \Delta_{UD} \) is an isospin asymmetry combination defined in ~\cite{deFlorian:2023zkc}. The evolution equation becomes
	\begin{equation}
		\frac{d \vec{\Delta f}^{\rm S}}{dt} = \left[ \frac{\alpha_s}{2\pi} \mathbf{P}^{(1,0)} + \left(\frac{\alpha_s}{2\pi}\right)^2 \mathbf{P}^{(2,0)} + \frac{\alpha}{2\pi} \mathbf{P}^{(0,1)} \right] \vec{\Delta f}^{\rm S},
		\label{eq:singlet_DGLAP_QCDQED}
	\end{equation}
	with \( \mathbf{P}^{(k,\ell)} \) being \( 4\times4 \) matrices. The LO QCD matrix \( \mathbf{P}^{(1,0)} \) and the LO QED matrix \( \mathbf{P}^{(0,1)} \) are given explicitly in Ref.~\cite{deFlorian:2023zkc}.\\
	The solution of the coupled system is constructed by factorizing the evolution operator into QCD and QED parts ~\cite{deFlorian:2023zkc}. For non-singlet distributions, the solution valid up to \( \mathcal{O}(\alpha_s^2, \alpha) \) is 
	
	\begin{equation}
		\Delta f_{\rm NS}(Q^2) = E^{\rm QCD}_{\rm NS}(Q^2,Q_0^2) \, E^{\rm QED}_{\rm NS}(Q^2,Q_0^2) \, \Delta f_{\rm NS}(Q_0^2),
		\label{eq:NS_factorization}
	\end{equation}
	with
	\begin{align}
		&E^{\rm QCD}_{\rm NS}(Q^2,Q_0^2) = \left( \frac{\alpha_s(Q^2)}{\alpha_s(Q_0^2)} \right)^{-\frac{\Delta P_{\rm NS}^{(1,0)}}{\beta_0}}  
		& \times \Bigg[ 1 \notag 
		&  - \frac{\alpha_s(Q^2)-\alpha_s(Q_0^2)}{2\pi\beta_0} \left( \Delta P_{\rm NS}^{(2,0)} - \frac{\beta_1}{2\beta_0} \Delta P_{\rm NS}^{(1,0)} \right) \Bigg],
		\label{eq:NS_QCD_evolution}
	\end{align}
	
	\begin{equation}
		E^{\rm QED}_{\rm NS}(Q^2,Q_0^2) = \left( \frac{\alpha(Q^2)}{\alpha(Q_0^2)} \right)^{-\frac{\Delta P_{\rm NS}^{(0,1)}}{\beta_0'}},
		\label{eq:NS_QED_evolution2}
	\end{equation}
	where \( \beta_0' \) is the QED beta-function coefficient.\\
	For the singlet sector, the QCD evolution operator is given by~\cite{Lampe:1998eu}
	
	\begin{equation}
		\mathbf{E}^{\rm QCD}(Q^2,Q_0^2) = \mathbf{U}(\alpha_s) \left( \frac{\alpha_s}{\alpha_{s,0}} \right)^{-\mathbf{P}^{(1,0)}/\beta_0} \mathbf{U}^{-1}(\alpha_{s,0}),
		\label{eq:singlet_QCD_operator}
	\end{equation}
	with \( \mathbf{U}(\alpha_s) = \mathbf{1} + \frac{\alpha_s}{2\pi} \mathbf{U}_1 + \cdots \) determined by the commutator condition
	
	\begin{equation}
		[\mathbf{U}_1, \mathbf{P}^{(1,0)}] = \mathbf{P}^{(2,0)} - \frac{\beta_1}{2\beta_0} \mathbf{P}^{(1,0)}.
		\label{eq:U1_commutator}
	\end{equation}
	
	The explicit solution in terms of eigenvalues \( \lambda_i \) and projectors \( \mathbf{e}_i \) of \( \mathbf{P}^{(1,0)} \) is
	
	\begin{multline}
		\mathbf{E}^{\rm QCD}(Q^2,Q_0^2) = \sum_{i=1}^4 \left( \frac{\alpha_s}{\alpha_{s,0}} \right)^{-\lambda_i/\beta_0} \Bigg[ \mathbf{e}_i \\
		- \frac{\alpha_{s,0}-\alpha_s}{2\pi\beta_0} \mathbf{e}_i \mathbf{R} \mathbf{e}_i 
		- \sum_{j \neq i} \frac{1}{2\pi\beta_0 + \lambda_j - \lambda_i} \left( \alpha_s \left( \frac{\alpha_s}{\alpha_{s,0}} \right)^{(\lambda_j-\lambda_i)/\beta_0} - \alpha_{s,0} \right) \mathbf{e}_i \mathbf{R} \mathbf{e}_j \Bigg],
		\label{eq:singlet_QCD_solution}
	\end{multline}
	
	where \( \mathbf{R} = \mathbf{P}^{(2,0)} - \frac{\beta_1}{2\beta_0} \mathbf{P}^{(1,0)} \). The QED evolution operator for the singlet is
	
	\begin{equation}
		\mathbf{E}^{\rm QED}(Q^2,Q_0^2) = \sum_{i=1}^4 \mathbf{e}_i' \left( \frac{\alpha}{\alpha_0} \right)^{-\lambda_i'/\beta_0'},
		\label{eq:singlet_QED_solution}
	\end{equation}
	
	with \( \lambda_i' \) and \( \mathbf{e}_i' \) the eigenvalues and projectors of \( \mathbf{P}^{(0,1)} \). The combined evolution, valid up to mixed \( \mathcal{O}(\alpha_s\alpha) \), is taken as the symmetric product
	
	\begin{multline}
		\tilde{\mathbf{E}}(Q^2,Q_0^2) = \frac{1}{2} \Big( \mathbf{E}^{\rm QED}(Q^2,Q_0^2) \, \mathbf{E}^{\rm QCD}(Q^2,Q_0^2) 
		+ \mathbf{E}^{\rm QCD}(Q^2,Q_0^2) \, \mathbf{E}^{\rm QED}(Q^2,Q_0^2) \Big),
		\label{eq:symmetric_combination}
	\end{multline}
	which eliminates the commutator \( [\mathbf{P}^{(1,0)}, \mathbf{P}^{(0,1)}] \) at the mixed order ~\cite{deFlorian:2023zkc}.

	\subsection{Application to the valon model}\label{valonmodel}

\begin{figure*}[htb]
		\vspace*{0.5cm}
		\includegraphics[clip,width=0.5\textwidth]{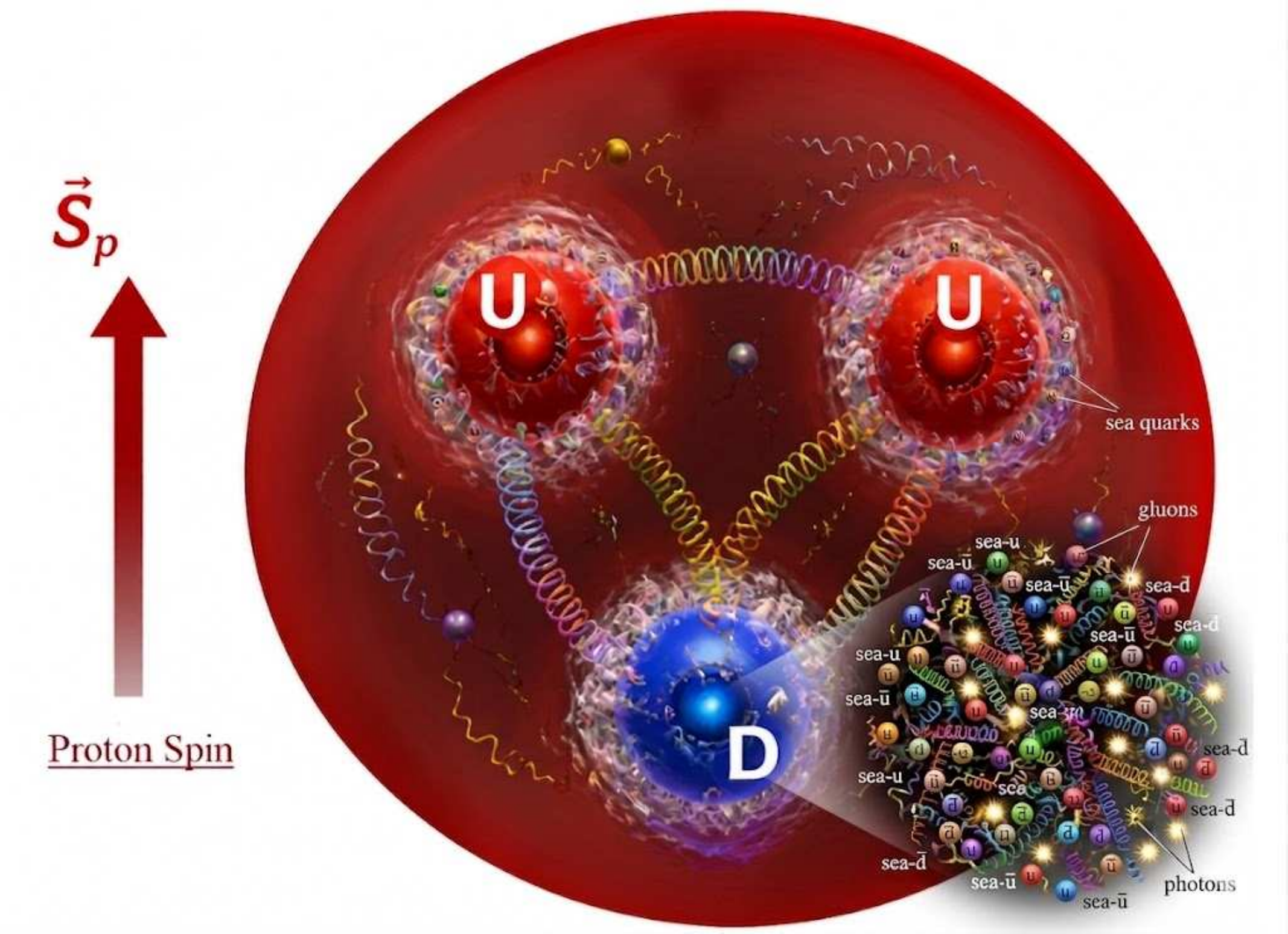}
		\begin{center}
			\caption{ {\small (color online) Schematic illustration of the proton structure in the valon model. The illustration was generated with the assistance of an AI image-generation tool.}  }
			\label{figvalon}
		\end{center}
	\end{figure*}

	In this section we present the theoretical framework of the valon model and its extension to incorporate QED corrections for the calculation of polarized parton distribution functions (PPDFs) of the proton. The valon model, originally developed by Hwa~\cite{Hwa:1979bx,Hwa:1994uha,Hwa:2002mv}, provides a phenomenological bridge between constituent quark degrees of freedom at low scales and the partonic structure observed in deep inelastic scattering (DIS) at high scales. Figure~\ref{figvalon} shows the Schematic picture of the proton structure in the valon model. \\
	The central concept of the valon model is that a hadron, such as the proton, can be viewed as a bound state of a small number of effective, non-point-like constituents called $"\textit{valons}"$. Each valon is itself a composite object, consisting of a valence quark dressed with a cloud of sea quarks, gluons and, crucially for this work, photons. This dressing is a manifestation of perturbative QCD and QED radiation from the valence quark. In this picture, the transition from the hadron to its partonic constituents occurs in two stages. At a low initial scale \( Q_0^2 \), the proton is essentially a bound state of three valons that carry its quantum numbers. As the resolution scale \( Q^2 \) increases, the internal structure of each valon is resolved, revealing the familiar infinite sea of partons.\\
	
	To calculate the polarized parton distributions in the valon model, the foundation of the model is the factorization of the hadron's polarized structure function into a convolution of two universal components.
	\begin{enumerate}
		\item \textbf{Valon helicity distributions}, \( \Delta G_{\text{valon}/p}(y) \), which describe the probability of finding a valon of a specific flavor inside a longitudinally polarized proton carrying a momentum fraction \( y \). These distributions are scale-independent and are determined once for a given hadron.
		\item \textbf{Polarized parton distributions inside a valon}, \( \Delta f_{i/\text{valon}}(z, Q^2) \), where \( i = q, \bar{q}, g, \gamma \). These describe the probability of finding a polarized parton of type \( i \) inside a valon carrying a momentum fraction \( z \) of the valon's momentum. They evolve with \( Q^2 \) according to the DGLAP equations.
	\end{enumerate}
	Consequently, the polarized parton distribution, with a convolution we hold
	\begin{equation}
		\Delta f_{i/p}(x,Q^2) = \sum_{\text{valons}} \int_x^1 \frac{dy}{y} \; \Delta G_{\text{valon}/p}(y) \; \Delta f_{i/\text{valon}}\!\left(\frac{x}{y},Q^2\right)
		\label{valon}.
	\end{equation}
	Following Ref.~\cite{Arash:2007wn}, we parametrize the valon helicity distributions in the proton as
	\begin{equation}
		\Delta G_{\text{valon}/p}(y) =  F_{\text{valon}}(y) \; G_{\text{valon}/p}^{\text{unpol}}(y),
	\end{equation}
	where \( G_{\text{valon}/p}^{\text{unpol}}(y) \) are the unpolarized valon distributions (known from earlier  studies~\cite{Hwa:2002mv,Arash:2003ci,Mottaghizadeh:2017nxc}) and the helicity factor \(  F_{\text{valon}}(y) \) takes the form
	\begin{equation}
		F_{j}(y) = N_j \, y^{\alpha_j} (1-y)^{\beta_j} \bigl(1 + a_j y^{1/2} + b_j y + c_j y^{3/2} + d_j y^{2}\bigr),
	\end{equation}
	with \( j = U, D \). The parameters \( \alpha_j, \beta_j, a_j, b_j, c_j, d_j, N_j \) are fixed by a fit to the world data on \( g_1^{p}(x,Q^2) \) at a reference scale; numerical values are given in Ref.~\cite{Arash:2007wn} (Table~1). Once determined, these distributions remain fixed for all \( Q^2 \).\\
	The internal structure of a valon is governed by perturbative QCD (and QED). We work in the \(\overline{\text{MS}}\) scheme with \( \Lambda_{\text{QCD}} = 0.2\;\text{GeV} \) and \( \Lambda_{\text{QED}} = 1.777\;\text{GeV} \) and also an initial scale \( Q_0^2 = 0.283\;\text{GeV}^2 \), which is interpreted as the constituent quark scale where the valon appears as a single quasi-particle. At this scale the valon consists solely of its valence quark, so the initial conditions for the polarized parton distributions inside a valon are:
	\begin{equation}
		\begin{gathered}
			\Delta f_{\text{valence}/\text{valon}}(z, Q_0^2) = \delta(z-1), \\
			\Delta f_{g/\text{valon}}(z, Q_0^2) = 0, \\
			\Delta f_{\gamma/\text{valon}}(z, Q_0^2) = 0,
		\end{gathered}
		\label{eq:initial_conditions}
	\end{equation}
	and all sea distributions are zero. The consistency of sea quark polarization within the valon with zero can also be explained on theoretical grounds. The valon structure emerges from perturbative dressing in quantum chromodynamics (QCD). In such processes involving massless quarks, helicity is conserved; consequently, hard gluons cannot induce sea polarization via perturbative mechanisms.\\
	To obtain the distributions of the PPDFs at higher scales, we solve the DGLAP evolution equations in Mellin \( N \)-space, where convolutions become ordinary products.
	Our calculation of the polarized proton PDFs proceeds in three well-defined steps:
	\begin{enumerate}
		\item \textbf{Fixed valon helicity distributions} \( \Delta G_{\text{valon}/p}(y) \) for the proton, taken from the fit of Ref.~~\cite{Arash:2007wn}.
		\item \textbf{Evolution inside a valon}: starting from the delta function initial condition at \( Q_0^2 = 0.283\;\text{GeV}^2 \), we solve the LO QED\(\otimes\)NLO QCD DGLAP equations in Mellin space. This yields the polarized parton distributions \( \Delta f_{i/\text{valon}}(z,Q^2) \) for each valon flavor.
		\item \textbf{Convolution}: the final PPDFs of the proton are obtained by performing the convolution integral~(\ref{valon}) at each scale \( Q^2 \).
	\end{enumerate}
	The predictive power of the valon model lies in this formalism: after the few parameters of the valon distributions are fixed at a low scale, the model predicts the proton's polarized parton structure at all higher scales solely through the perturbative evolution equations, without further adjustment. This makes it an ideal tool for studying the impact of QED corrections, particularly in high energy regimes where experimental data are sparse. In the following sections we present the numerical results obtained by implementing this procedure for the polarized proton structure function $ g_1^p(x,Q^2) $ and its constituent PPDFs.

	\section{Results and discussion}\label{results}
	
\begin{figure*}[htb]
		\vspace*{0.5cm}
		\includegraphics[clip,width=0.49\textwidth]{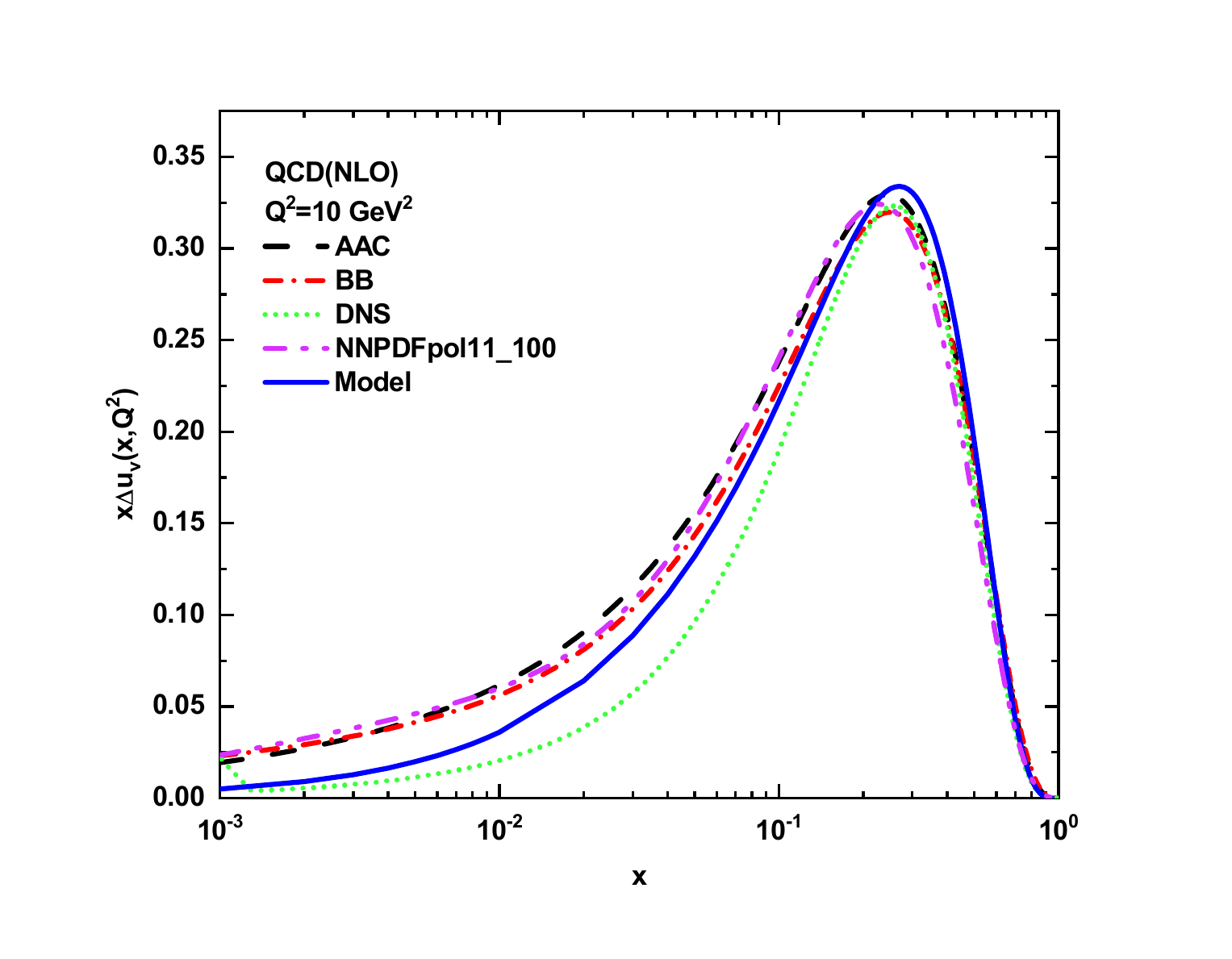}
		\includegraphics[clip,width=0.49\textwidth]{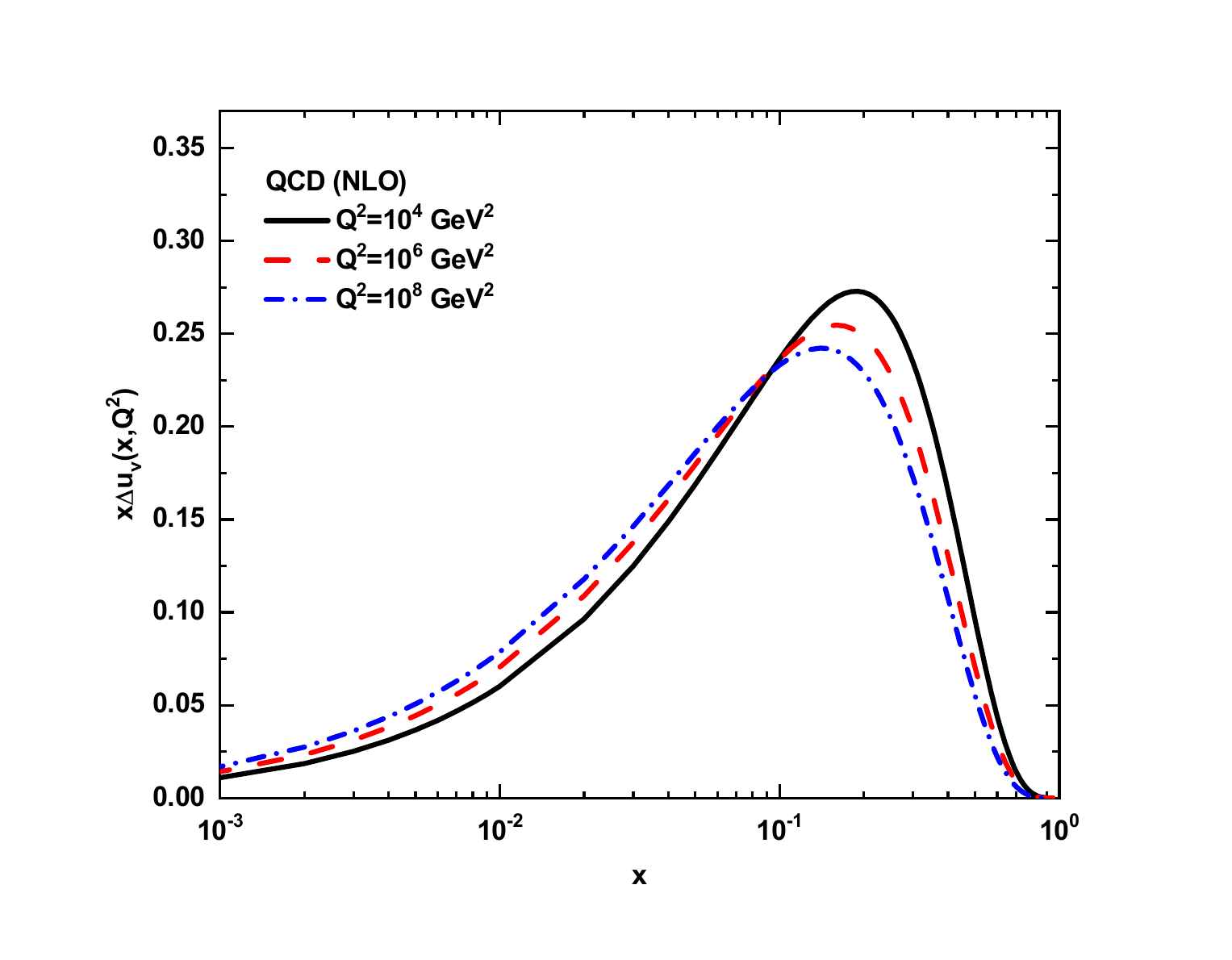}
		\begin{center}
			\caption{ {\small (color online)\textbf{Left:} QCD predictions for $x \Delta u_v(x,Q^2)$ from the valon model and comparison with other phenomenological models. 							\textbf{Right:} The valon model results for $\Delta u_v(x,Q^2)$ at $Q^2 = 10^4,\ 10^6,\ 10^8\ \mathrm{GeV}^2$. }  }
			\label{uvalQCD}
		\end{center}
	\end{figure*}

\begin{figure*}[htb]
		\vspace*{0.5cm}
		\includegraphics[clip,width=0.49\textwidth]{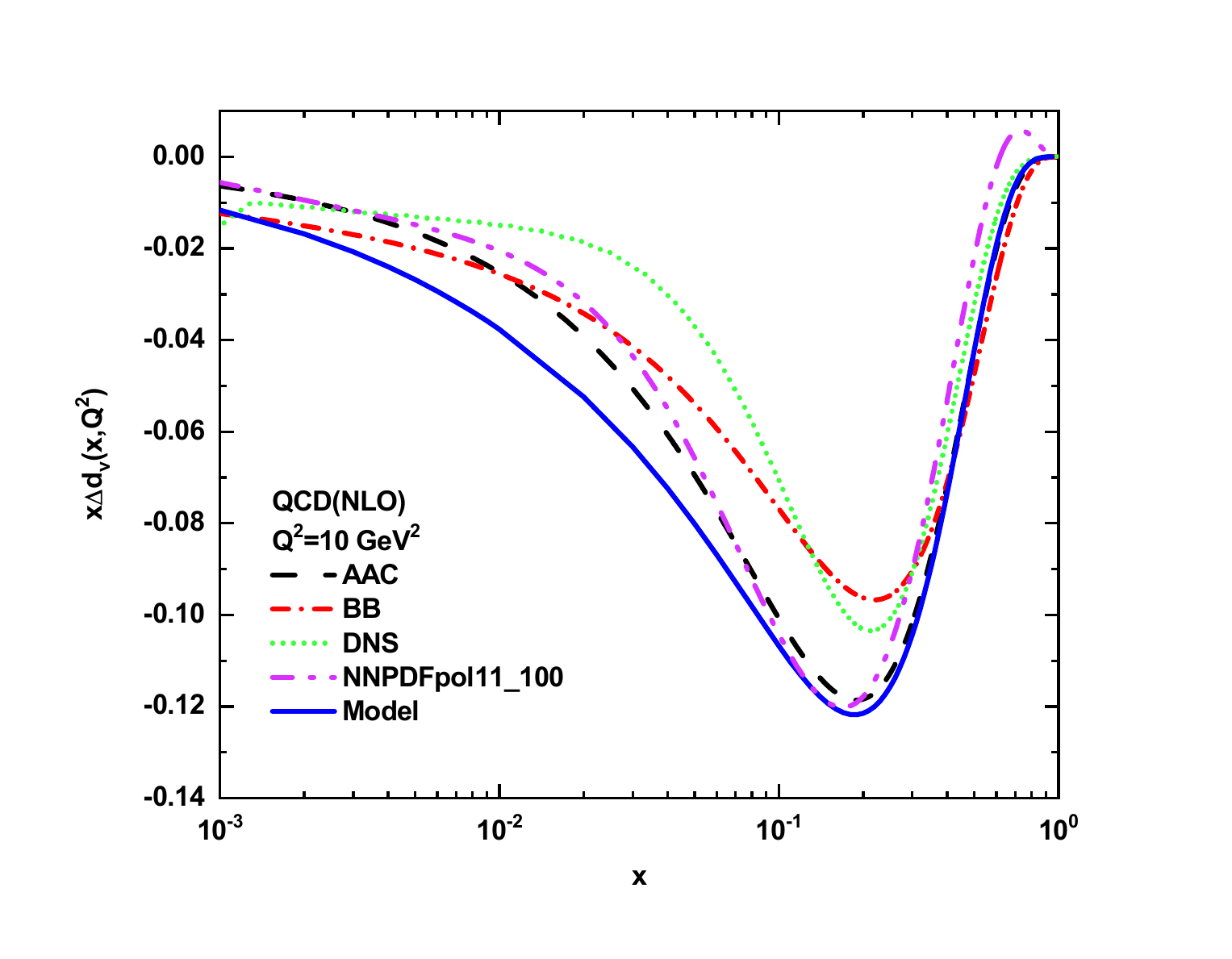}
		\includegraphics[clip,width=0.49\textwidth]{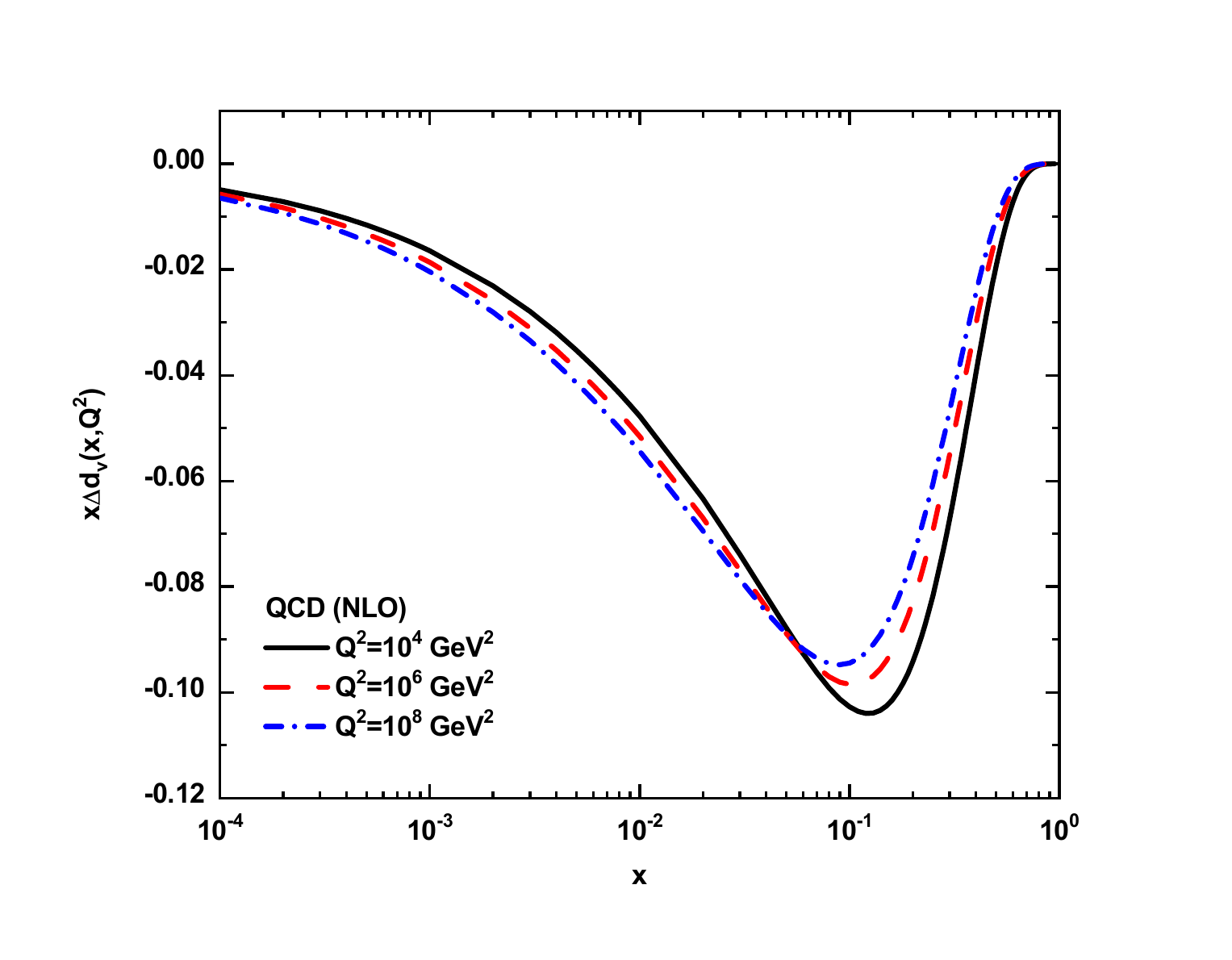}
		\begin{center}
			\caption{ {\small (color online)\textbf{Left:} QCD predictions for $x \Delta d_v(x,Q^2)$ from the valon model and comparison with other phenomenological models. 							\textbf{Right:} The valon model results for $\Delta d_v(x,Q^2)$ at $Q^2 = 10^4,\ 10^6,\ 10^8\ \mathrm{GeV}^2$.}  }
			\label{dvalQCD}
		\end{center}
	\end{figure*}

\begin{figure*}[htb]
		\vspace*{0.5cm}
		\includegraphics[clip,width=0.49\textwidth]{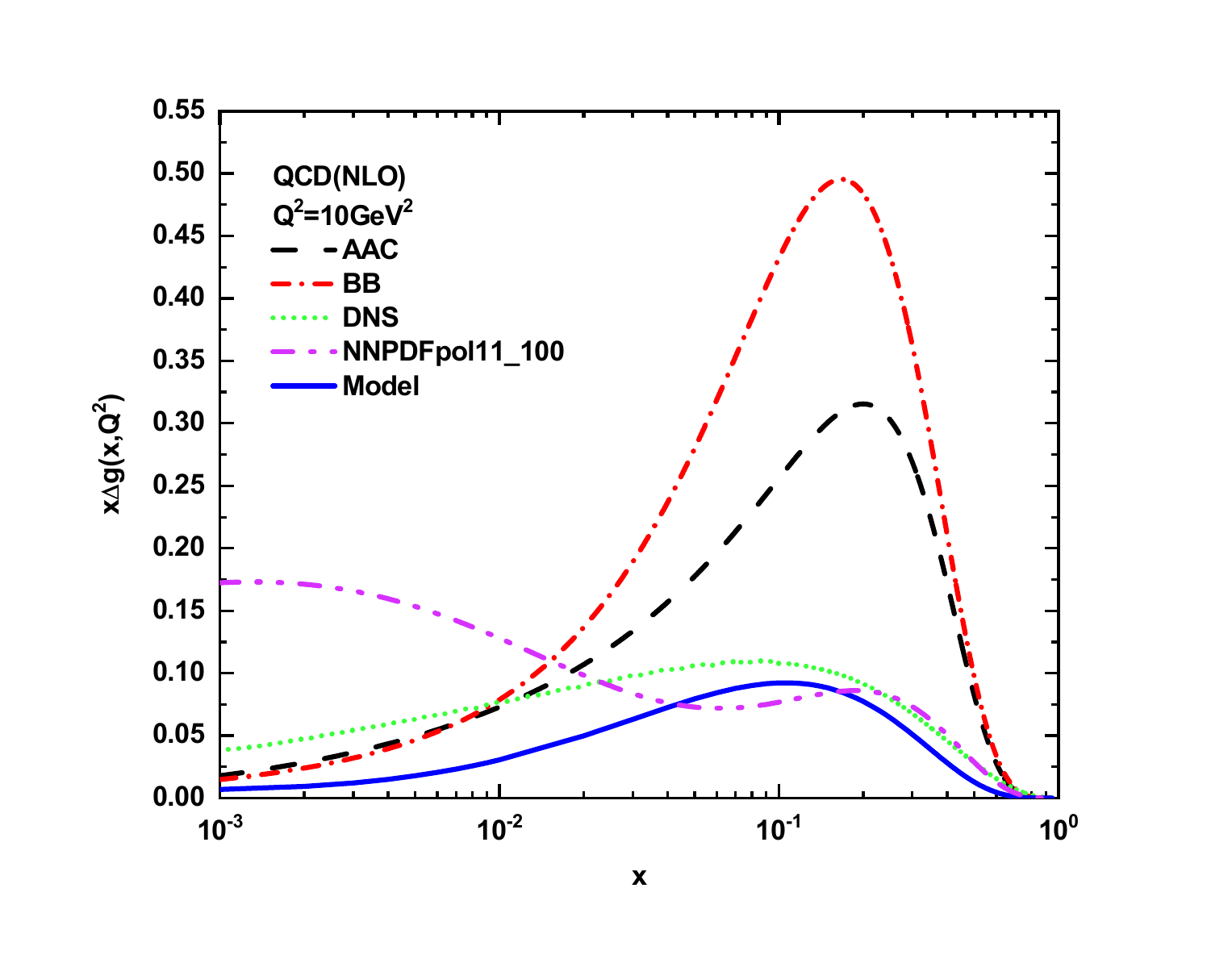}
		\includegraphics[clip,width=0.49\textwidth]{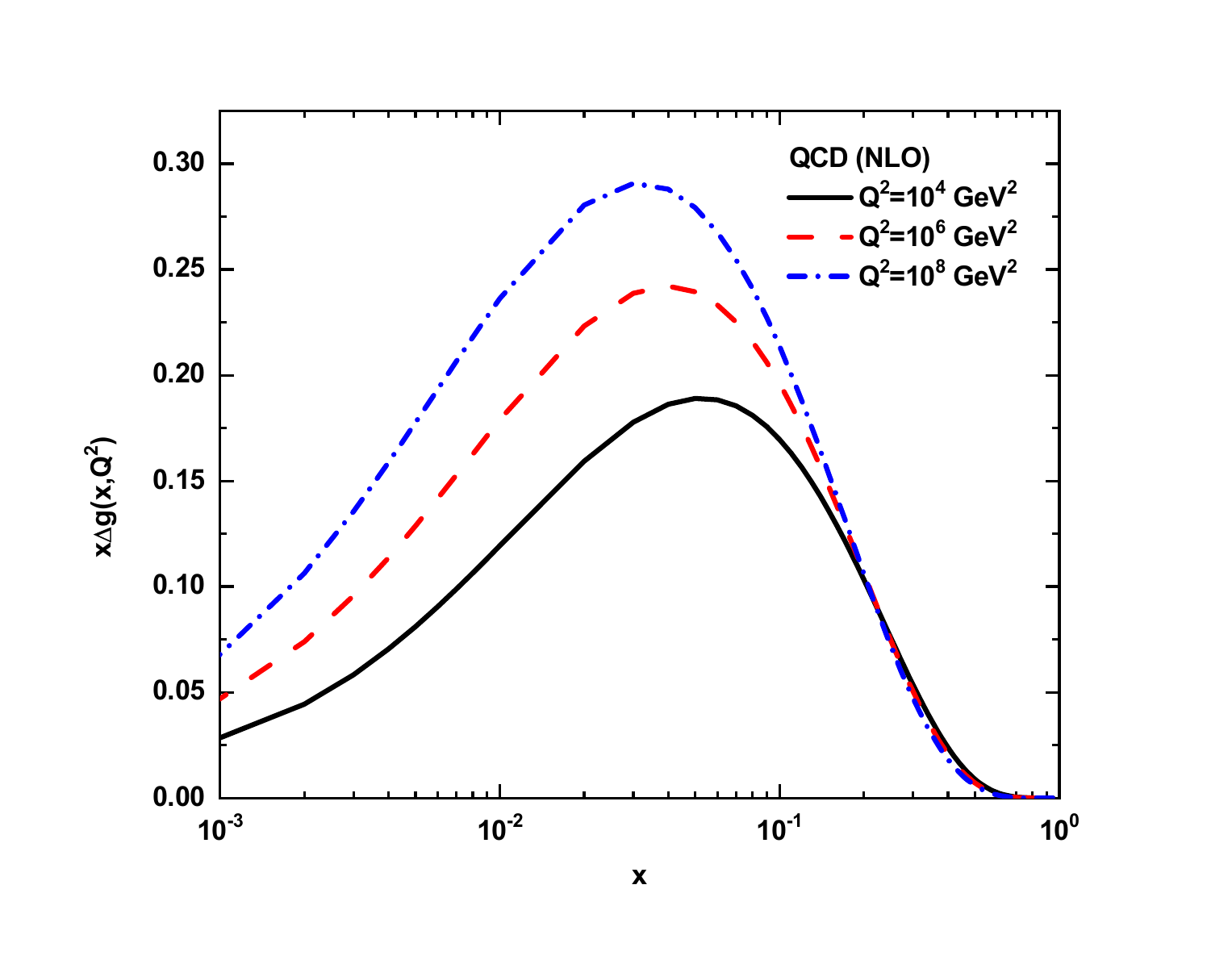}
		\begin{center}
			\caption{ {\small (color online)\textbf{Left:} QCD predictions for $x \Delta g(x,Q^2)$ from the valon model and comparison with other phenomenological models. 							\textbf{Right:} The valon model results for $x \Delta g(x,Q^2)$ at $Q^2 = 10^4,\ 10^6,\ 10^8\ \mathrm{GeV}^2$.}  }
			\label{gluonQCD}
		\end{center}
	\end{figure*}

\begin{figure*}[htb]
		\vspace*{0.5cm}
		\includegraphics[clip,width=0.49\textwidth]{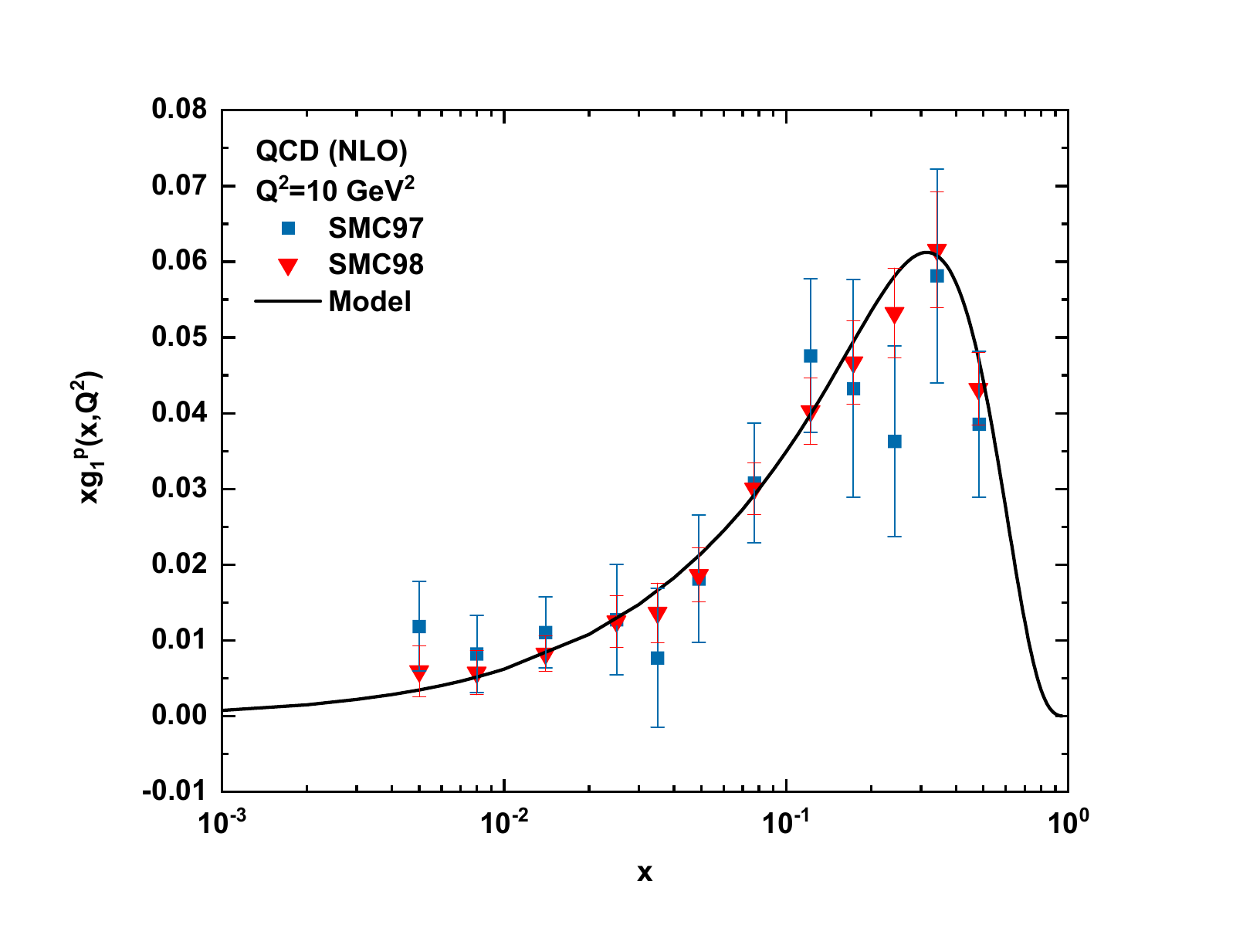}
		\includegraphics[clip,width=0.49\textwidth]{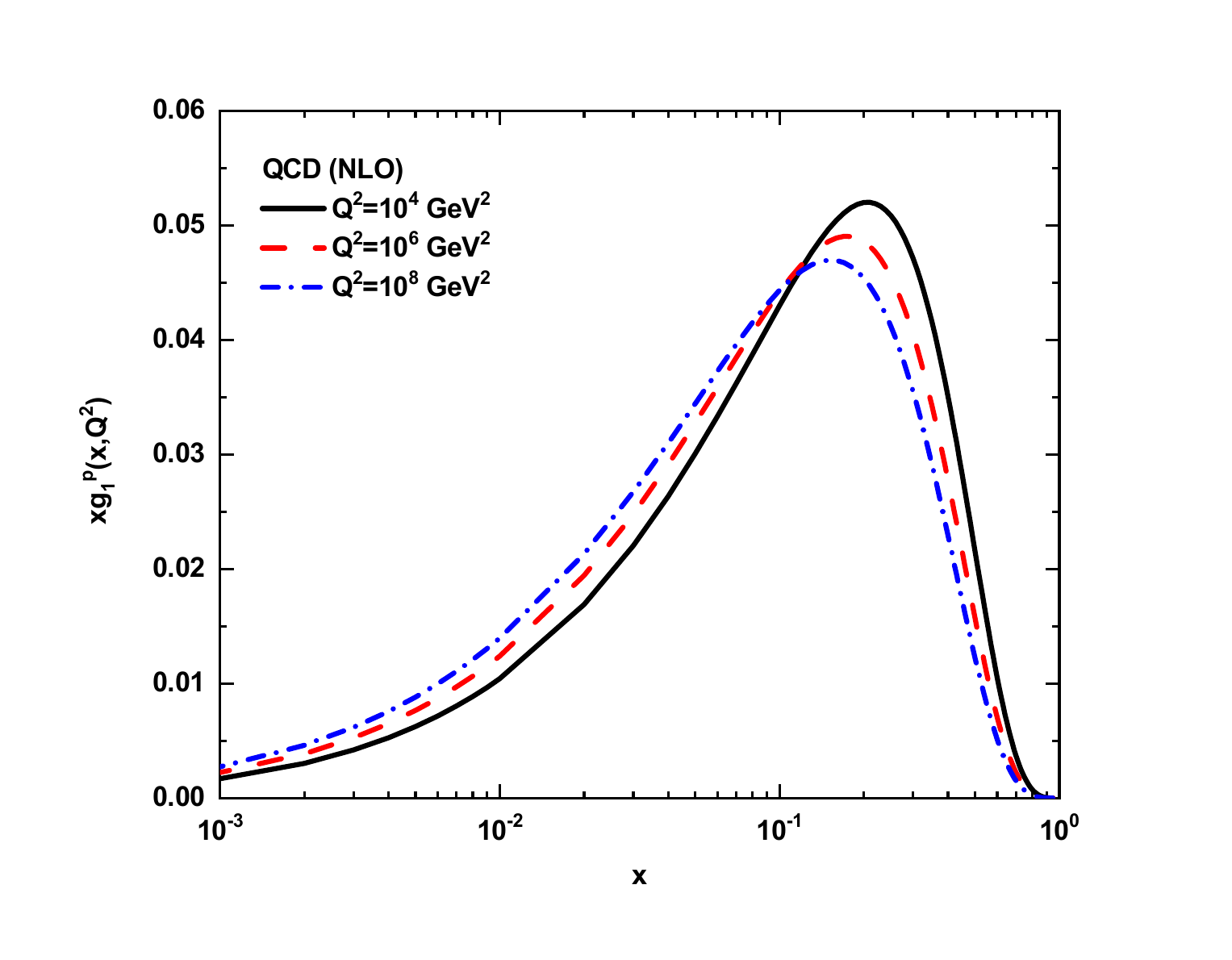}
		\begin{center}
			\caption{ {\small (color online)\textbf{Left:} QCD predictions for $x g_1^p(x,Q^2)$ from the valon model and comparison with some experimental data. 							\textbf{Right:} The valon model results for $x g_1^p(x,Q^2)$  at $Q^2 = 10^4,\ 10^6,\ 10^8\ \mathrm{GeV}^2$.}  }
			\label{g1QCD}
		\end{center}
	\end{figure*}

\begin{figure*}[htb]
		\vspace*{0.5cm}
		\includegraphics[clip,width=0.49\textwidth]{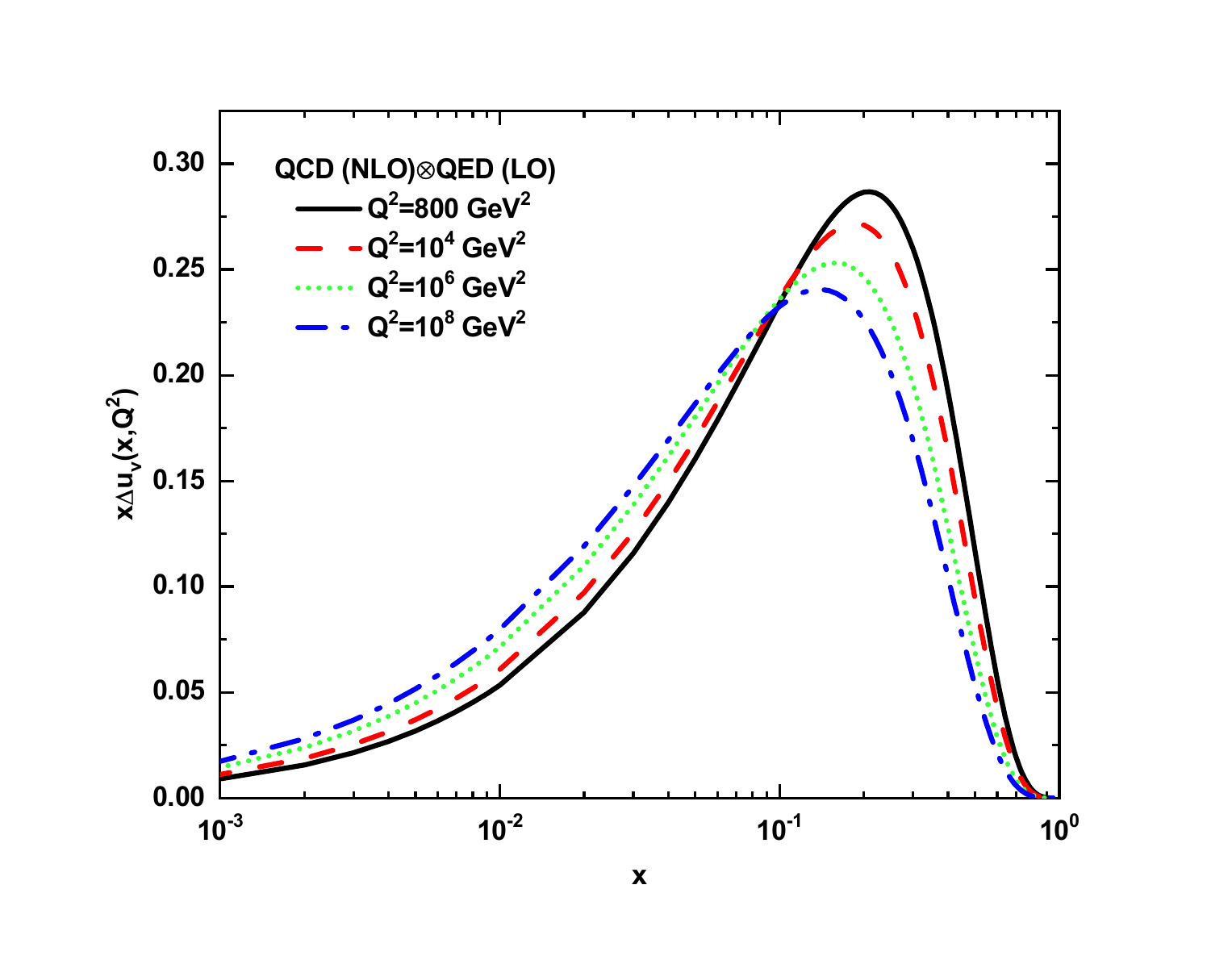}
		\includegraphics[clip,width=0.49\textwidth]{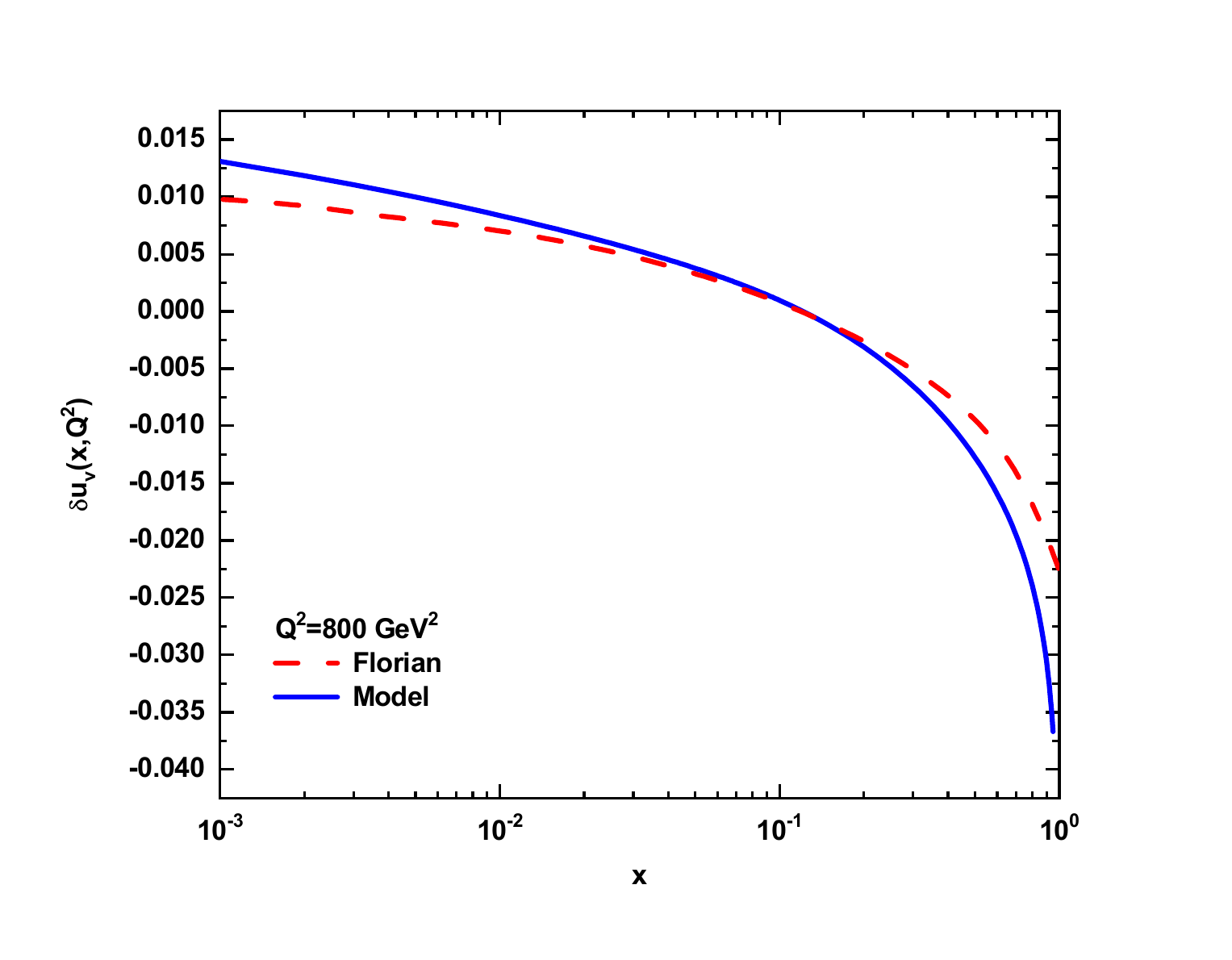}
		\begin{center}
			\caption{ {\small (color online) \textbf{Left:} QED correction to the  $x \Delta u_v(x,Q^2)$ in the valon model for  $Q^2 = 800,\ 10^4,\ 10^6,\ 10^8\ \mathrm{GeV}^2$.					\textbf{Right:} The relative QED correction $\delta  u_v(x,Q^2)$   at $Q^2 = 800\ \mathrm{GeV}^2$ and comparision with ~\cite{deFlorian:2023zkc}.}  }
			\label{uvalQED}
		\end{center}
	\end{figure*}

	In this section, we present the results obtained for the polarized parton distribution functions, both without and with QED corrections to the DGLAP evolution equations.
 First, the QCD DGLAP evolution equations are  run  in the VFNS  and in  the \(\overline{\text{MS}}\) scheme to calculate the PPDFs  without including the QED corrections.
	The extracted NLO polarized PDFs are plotted in Fig.~\ref{uvalQCD}, Fig.~\ref{dvalQCD},  and  Fig.~\ref{gluonQCD} for $x \Delta u_v(x,Q^2)$, $x \Delta d_v(x,Q^2)$,   and $x \Delta g(x,Q^2)$ distributions. In the left panels of these figures, the results of the valon model are compared with phenomenological extractions: AAC (Asymmetry Analysis Collaboration) 
	\cite{Goto:1999by,Hirai:2008aj} (dashed line), 
	BB (Blümlein-Böttcher) \cite{Bluemlein:2002be} (dotted line), 
	DNS (de Florian-Navarro-Sassot) \cite{deFlorian:2005mw} (dash-dotted line), and  those from NNPDFpol1.1 NLO global fit \cite{Nocera:2014gqa}.  
	The distributions are shown as a function of Bjorken-$x$ in the range 
	$10^{-3} \leq x \leq 1$ on a logarithmic scale. 
	In the right panel,  valon model predictions show for $x \Delta u_v(x,Q^2)$, $x \Delta d_v(x,Q^2)$,   and $x \Delta g(x,Q^2)$ at ultra-high  energy scales beyond current experimental reach: $Q^2 = 10^4$ GeV$^2$ (solid line),  $Q^2 = 10^6$ GeV$^2$ (dashed line), and $Q^2 = 10^8$ GeV$^2$ (dotted line).\\ 
	The evolution demonstrates the characteristic QCD scaling violations: as $Q^2$ increases, the valence distributions broaden toward lower $x$ due to perturbative gluon radiation, while the peak magnitude decreases and shifts to smaller momentum fractions.\\
	Figure~\ref{g1QCD} displays the polarized proton structure function $x g_1^p(x,Q^2)$ as a function of the momentum fraction $x$ at various scales. In the left panel, we  compares the valon model predictions (using only the QCD DGLAP evolution equations) with experimental data from polarized deep-inelastic scattering experiments at $Q^2 = 10\ \mathrm{GeV}^2$ . The right panel also shows the valon model results at three extremely high scales: $Q^2 = 10^4$, $10^6$, and $10^8\ \mathrm{GeV}^2$, where no experimental measurements are yet available  (It also used  the QCD DGLAP evolution equations ).
	The valon model reproduces the main features of the data: a positive $x g_1^p(x,Q^2)$ across most $x$ values, a peak around $x \sim 0.1-0.2$, and a rise towards small $x$ due to gluon contributions. The results show acceptable agreement with the experimental data and their uncertainties.\\
	Figure~\ref{uvalQED} illustrates the impact of QED corrections on the polarized valence up-quark distribution $x \Delta u_v(x,Q^2)$ as predicted by the valon model. The left panel of this figure shows the absolute distribution including QED corrections at four different scales: $Q^2 = 800$, $10^4$, $10^6$, and $10^8\ \mathrm{GeV}^2$. As the scale increases, the distribution shifts toward smaller $x$ due to QCD and QED radiation, with the peak moving from $x \sim 0.2$ at $800\ \mathrm{GeV}^2$ to $x \sim 0.05$ at $10^8\ \mathrm{GeV}^2$. The magnitude at the peak decreases by about $25\%$ over this range. The QED corrections themselves are modest, as quantified in the right panel.\\
 This figure, in the right panel, shows the relative QED correction $\delta u_v(x,Q^2)$ at $Q^2 = 800\ \mathrm{GeV}^2$, defined as the difference between the distributions with and without QED divided by the pure QCD result:
	
	\begin{equation}
		\delta f = \frac{f_{\text{with QED}} - f_{\text{no QED}}}{f_{\text{no QED}}},
	\end{equation}
	
\begin{figure*}[htb]
		\vspace*{0.5cm}
		\includegraphics[clip,width=0.49\textwidth]{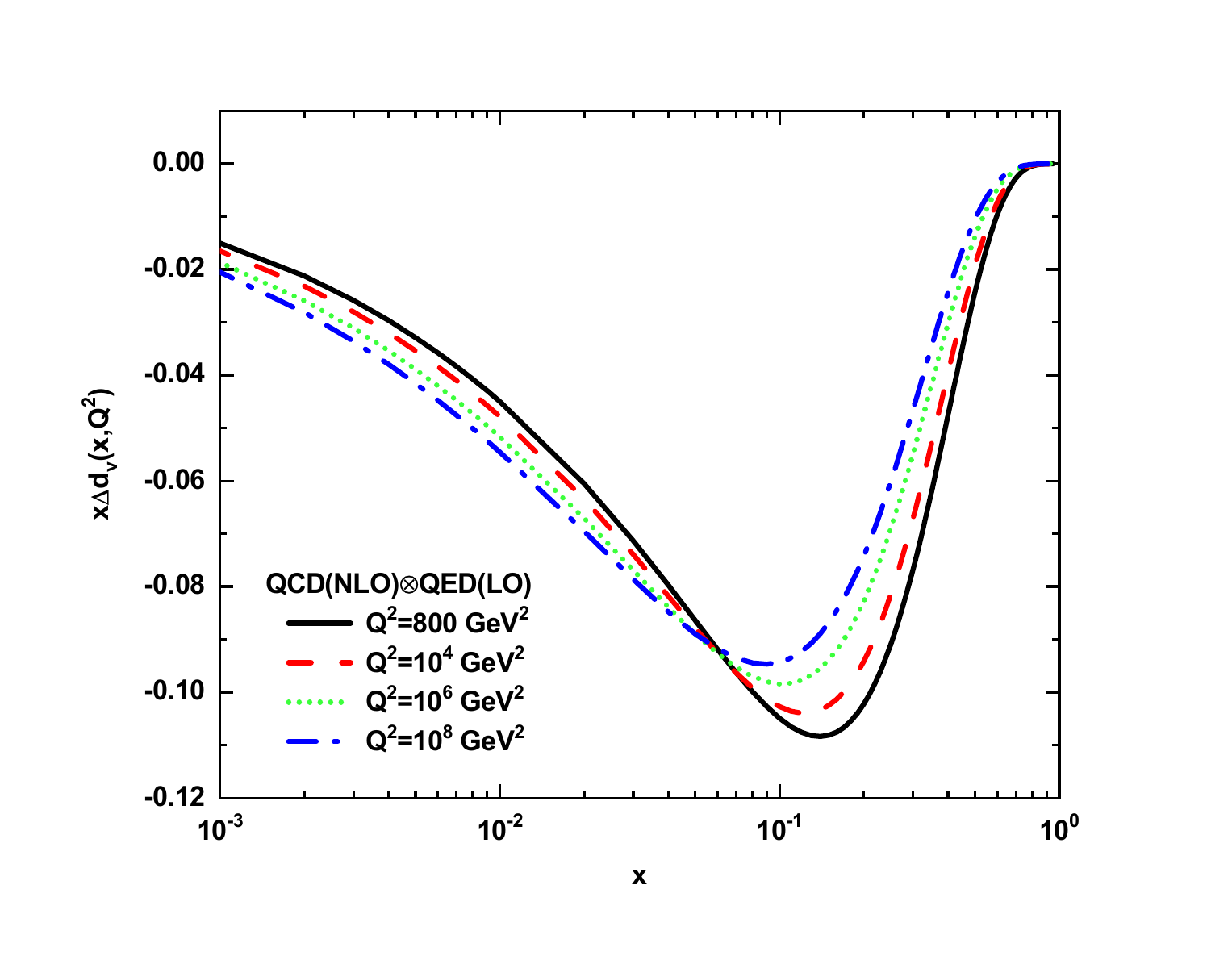}
		\includegraphics[clip,width=0.49\textwidth]{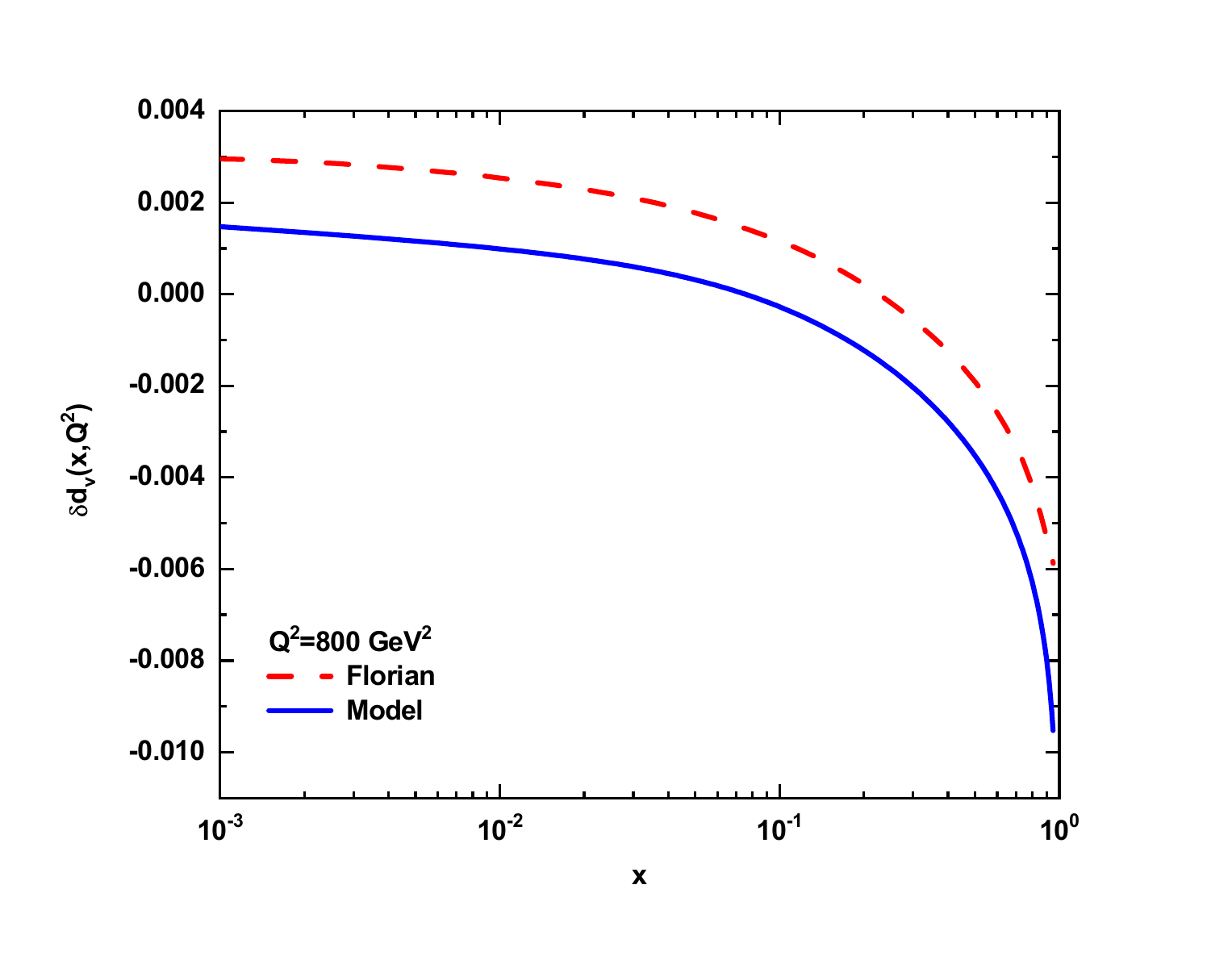}
		\begin{center}
			\caption{ {\small (color online) \textbf{Left:} QED correction to the  $x \Delta d_v(x,Q^2)$ in the valon model for  $Q^2 = 800,\ 10^4,\ 10^6,\ 10^8\ \mathrm{GeV}^2$.					\textbf{Right:} The relative QED correction $\delta  d_v(x,Q^2)$   at $Q^2 = 800\ \mathrm{GeV}^2$ and comparision with ~\cite{deFlorian:2023zkc}.}  }
			\label{dvalQED}
		\end{center}
	\end{figure*}

\begin{figure*}[htb]
		\vspace*{0.5cm}
		\includegraphics[clip,width=0.49\textwidth]{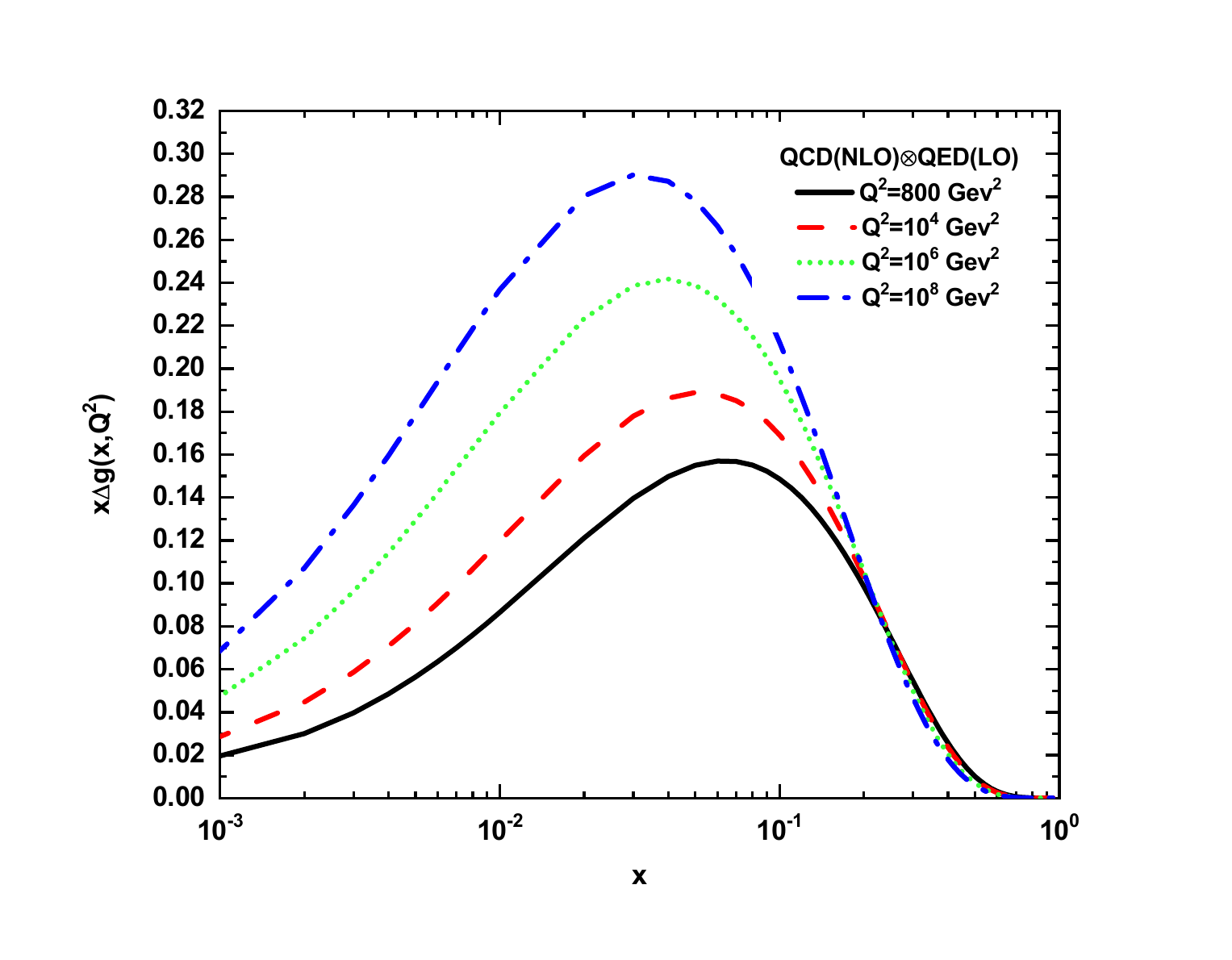}
		\includegraphics[clip,width=0.49\textwidth]{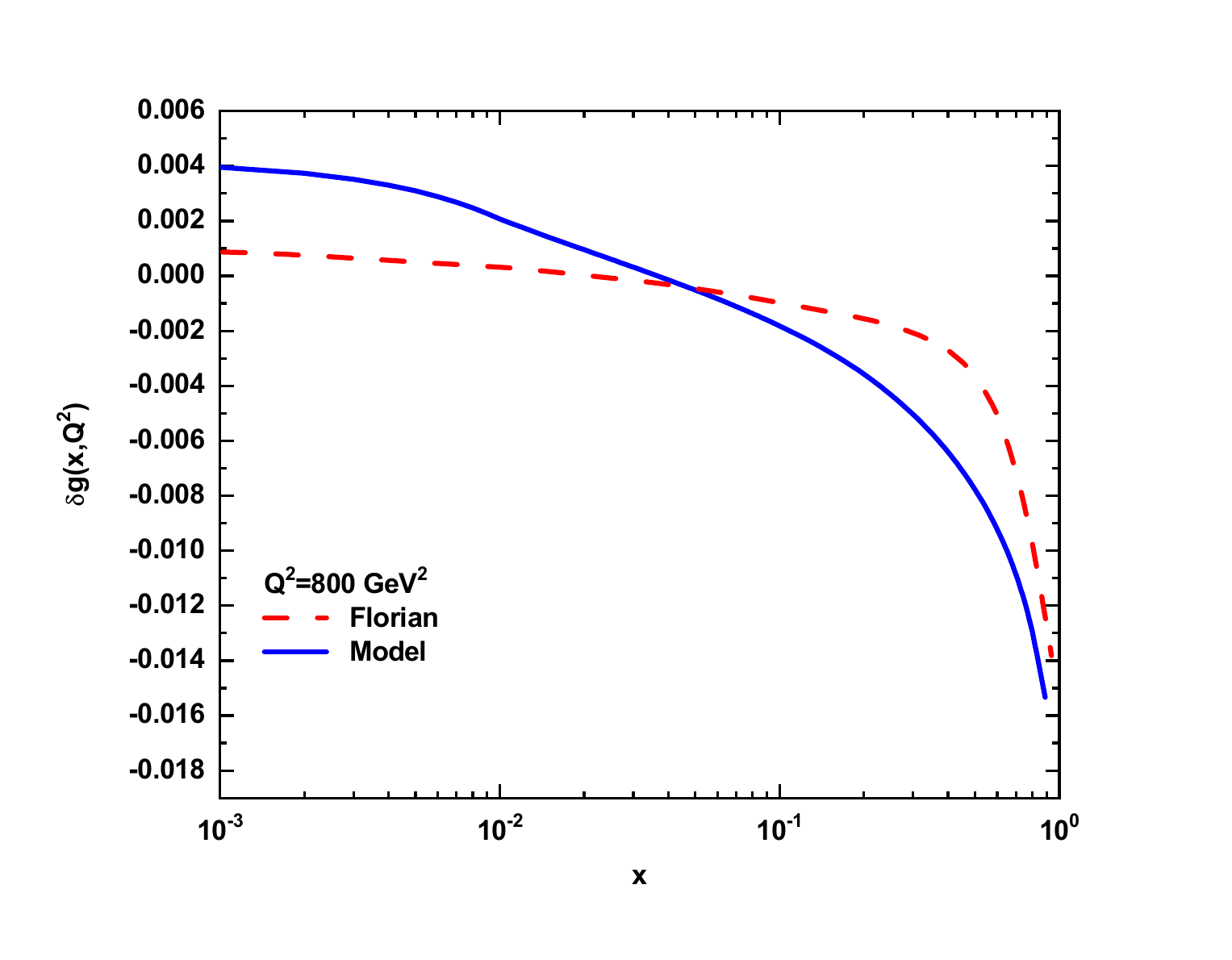}
		\begin{center}
			\caption{ {\small (color online) \textbf{Left:} QED correction to the  $x \Delta g(x,Q^2)$ in the valon model for  $Q^2 = 800,\ 10^4,\ 10^6,\ 10^8\ \mathrm{GeV}^2$.					\textbf{Right:} The relative QED correction $\delta  g(x,Q^2)$   at $Q^2 = 800\ \mathrm{GeV}^2$ and comparision with ~\cite{deFlorian:2023zkc}.}  }
			\label{gluQED}
		\end{center}
	\end{figure*}

	The valon model prediction (solid curve) is compared with the phenomenological model of ~\cite{deFlorian:2023zkc} (dashed line). Both approaches are in nice agreement across the entire $x$ range, with $\delta u_v$ being negative (meaning QED reduces the distribution) and typically between $1\%$ and $3\%$ over $10^{-3} < x < 0.5$. At very small $x$ ($x < 10^{-3}$) and very large $x$ ($x > 0.7$), the relative correction grows in magnitude and reaching approximately  $10\%$ to $15\%$, but these regions correspond to where the distribution itself is extremely small, so the absolute effect remains negligible for most observable. Our results follow the results of  ~\cite{deFlorian:2023zkc} over the whole range.\\
	Figure~\ref{dvalQED} presents the effect of QED corrections on the polarized valence down-quark distribution $x \Delta d_v(x,Q^2)$ in the valon model. The absolute distribution including QED corrections at scales $Q^2 = 800$, $10^4$, $10^6$, and $10^8\ \mathrm{GeV}^2$ is shown in the left panel. As with the up-valence case, increasing the scale shifts the distribution toward smaller $x$ due to radiation. However, unlike $\Delta u_v(x,Q^2)$, the down-valence distribution is negative across the entire $x$ range and magnitude of $x \Delta d_v(x,Q^2)$ is roughly half that of $x \Delta u_v(x,Q^2)$, and its peak shifts from $x \sim 0.2$ at $800\ \mathrm{GeV}^2$ to $x \sim 0.05$ at $10^8\ \mathrm{GeV}^2$.\\ 
	The right panel displays the relative QED correction $\delta d_v(x,Q^2)$ at $Q^2 = 800\ \mathrm{GeV}^2$. The valon model result (solid curve) is compared with those from ~\cite{deFlorian:2023zkc} (dashed line). The  two approaches show  nice agreement over the entire $x$.\\
	Figure~\ref{gluQED} shows the impact of QED corrections on the polarized gluon distribution $x \Delta g(x,Q^2)$ as predicted by the valon model. The left panel displays the absolute distribution including QED corrections at scales $Q^2 = 800$, $10^4$, $10^6$, and $10^8\ \mathrm{GeV}^2$. The gluon distribution is positive over most of the $x$ range, with a peak around $x \sim 0.1$ at $800\ \mathrm{GeV}^2$. As the scale increases, the peak shifts toward smaller $x$ ($x \sim 0.02$ at $10^8\ \mathrm{GeV}^2$) and its magnitude grows due to the large number of gluon-splitting processes, consistent with QCD expectations. The QED corrections modify this behavior in a non-trivial way, as quantified in the right panel.\\ 
		The right panel presents the relative QED correction $\delta g$ at $Q^2 = 800\ \mathrm{GeV}^2$. The result of the valon model (solid curve) is compared with the phenomenological model of \cite{deFlorian:2023zkc} (dashed line). 
 The two approaches show approximate agreement. Unlike the valence quark cases, where the relative correction was uniformly negative, $\delta g$ exhibits a change of sign: it is positive (up to $2\%$) for $x < 0.1$ and negative (down to $3\%$) for $x > 0.2$. This sign change arises from the structure of the QED splitting kernels: at small $x$, photon emission from quarks feeds into the gluon via the $q \to g$ splitting, increasing $\Delta g(x,Q^2)$; at large $x$, the dominant effect is the splitting $g \to q \bar{q}$ where the photon couples to the produced quarks, reducing the gluon density. The magnitude of $\delta g$ remains within $ 3\%$ for $10^{-3} < x < 0.8$, confirming that QED corrections to the polarized gluon are at the few-percent level, comparable to the expected precision of future EIC measurements. Here, we capture this subtle behavior without additional free parameters.\\
	
	\begin{figure*}[htb]
		\vspace*{0.5cm}
		\includegraphics[clip,width=0.49\textwidth]{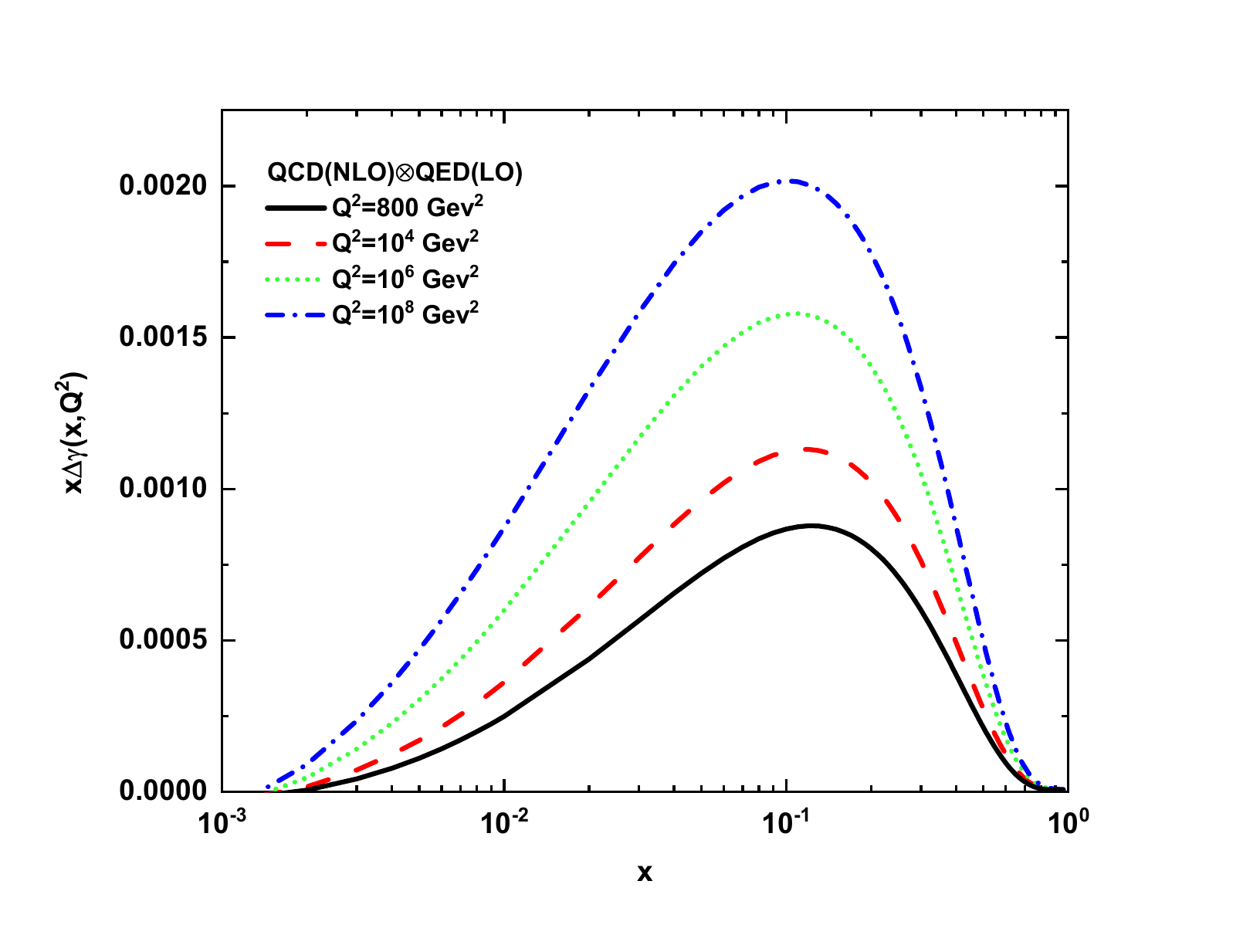}
		\includegraphics[clip,width=0.49\textwidth]{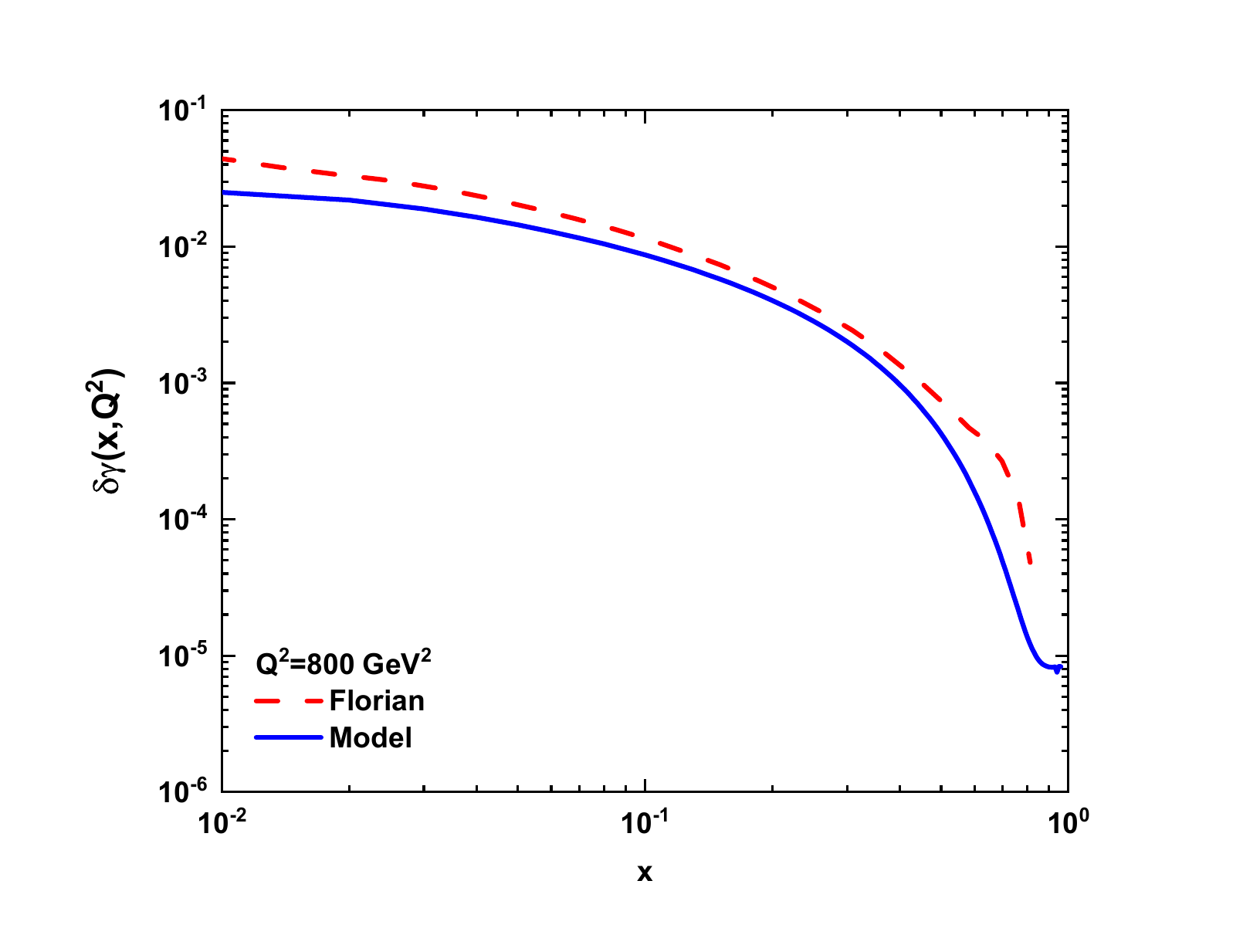}
		\begin{center}
			\caption{ {\small (color online) \textbf{Left:} QED correction to the  $x \Delta \gamma(x,Q^2)$ in the valon model for  $Q^2 = 800,\ 10^4,\ 10^6,\ 10^8\ \mathrm{GeV}^2$.					\textbf{Right:} The relative QED correction $\delta \gamma(x,Q^2)$   at $Q^2 = 800\ \mathrm{GeV}^2$ and comparision with ~\cite{deFlorian:2023zkc}.}  }
			\label{photonQED}
		\end{center}
	\end{figure*}

	\begin{figure*}[htb]
		\vspace*{0.5cm}
		\includegraphics[clip,width=0.49\textwidth]{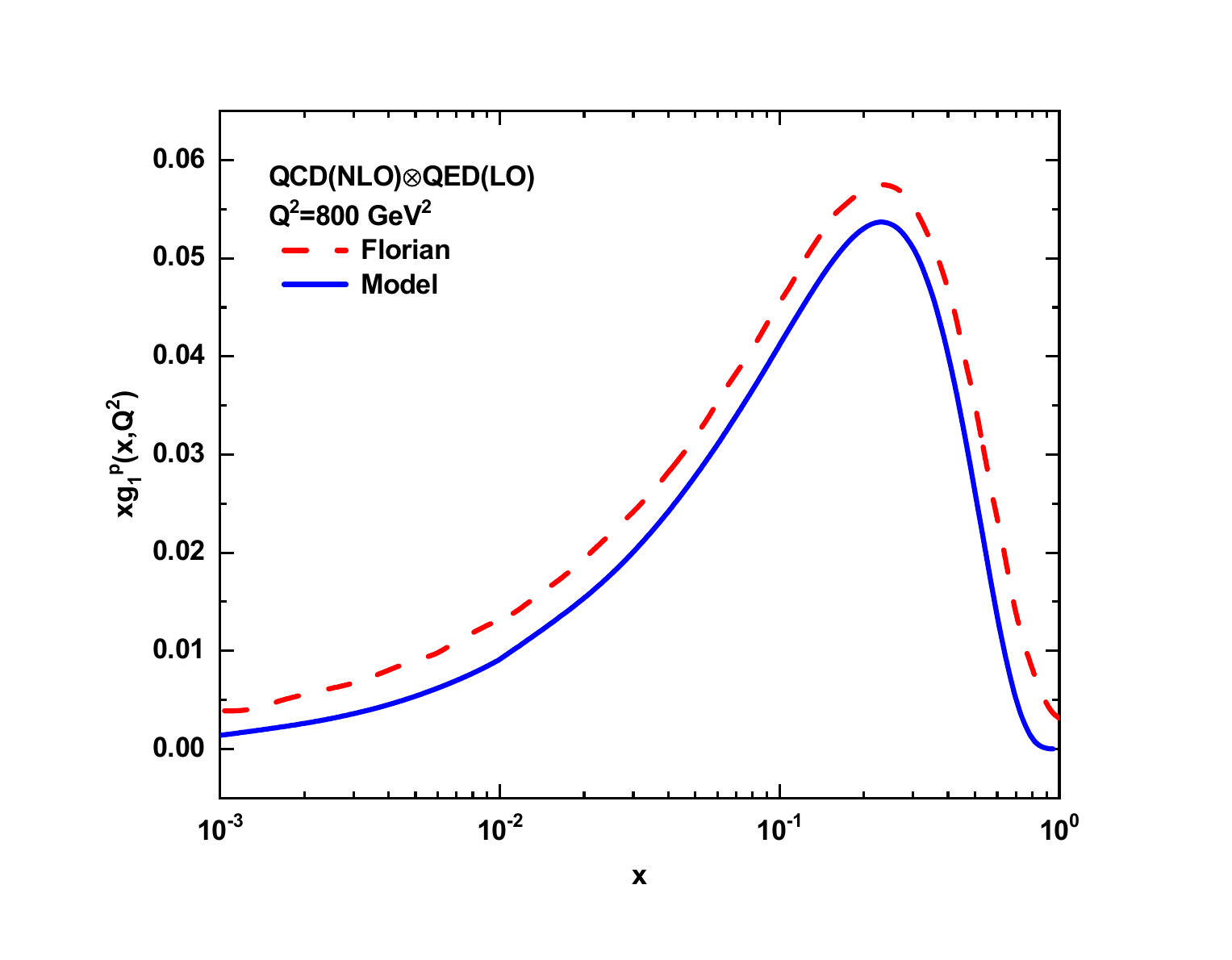}
		\begin{center}
			\caption{ {\small (color online)  Polarized proton structure function with QED corrections, $x g_1^p(x,Q^2)$ at $Q^2 = 800\ \mathrm{GeV}^2$ and comparison with ~\cite{deFlorian:2023zkc}.}}
			\label{g1QED}
		\end{center}
	\end{figure*}
	Figure~\ref{photonQED} presents the polarized photon distribution $x \Delta \gamma(x,Q^2)$ as predicted by the valon model. The photon distribution does not exist in pure QCD and appears only when QED corrections are included. The left panel shows the absolute distribution at four different scales: $Q^2 = 800$, $10^4$, $10^6$, and $10^8\ \mathrm{GeV}^2$. At $Q^2 = 800\ \mathrm{GeV}^2$, the polarized photon distribution is positive and peaked around $x \sim 0.1$, with a magnitude roughly an order of magnitude smaller than the gluon distribution. As the scale increases, the peak shifts toward smaller $x$ ($x \sim 0.02$ at $10^8\ \mathrm{GeV}^2$) and its magnitude grows, driven primarily by the splitting $q \to q \gamma$ and $\gamma \to q \bar{q}$ processes. This growth reflects the fact that the photon PDF is radiatively generated from quarks.
	The right panel displays the relative QED correction $\delta \gamma(x,Q^2)$ at $Q^2 = 800\ \mathrm{GeV}^2$. Since $\Delta \gamma$ is identically zero in the absence of QED, the "no QED" baseline is defined as the result obtained when all QED splitting functions and the photon evolution are turned off, i.e., $\Delta \gamma_{\text{no QED}} \equiv 0$. Therefore, the relative correction as defined diverges; instead, the right panel in practice compares the valon model prediction for $\Delta \gamma$ (solid curve) with the phenomenological model of  ~\cite{deFlorian:2023zkc} (dashed line) for scenario C. In this scenario, the initial photon distribution is similar to the one adopted in our analysis, for which the initial photon distribution is set to zero. The two curves are in nice agreement across the entire $x$ range, with differences below $5\%$ for $x > 10^{-3}$.\\
	Figure~\ref{g1QED} presents the polarized proton structure function $x g_1^p(x,Q^2)$ at $Q^2 = 800\ \mathrm{GeV}^2$, a scale accessible at modern fixed-target and collider experiments. We compare the valon model prediction including QED corrections (solid curve) with the prediction  of ~\cite{deFlorian:2023zkc} (dashed line). The valon model is in good agreement with those from  ~\cite{deFlorian:2023zkc} across the entire $x$ range, with relative  deviations of  $2\%$ for $10^{-3} < x < 0.7$.\\
In the final section of this study, the scale dependence of the polarized parton moments is investigated. The first Mellin moments are defined as:
	\begin{equation}
    \Delta f^{(1)}(Q^2) = \int_0^1 dx \, \Delta f(x, Q^2),
	\end{equation}
where \(f = u_v, d_v, \Sigma, g, \gamma\). The first Mellin moment represents the contribution of each parton to the proton spin. Their numerical values obtained from the QCD+QED improved DGLAP evolution are summarized in Table~\ref{table:first_moments}.

\begin{table}[!htbp]
    \centering
    \caption{The first moments for the polarized PDFs ($\Delta u_v$, $\Delta d_v$, $\Delta\Sigma$, $\Delta g$ and $\Delta\gamma$) at different $Q^2$ values.}
    \label{table:first_moments}
    \sisetup{
        scientific-notation = true,
        round-mode          = places,
        round-precision     = 4,
        table-format        = -1.4e2
    }
    \begin{tabular}{|l|*{6}{S|}}
        \hline
        \multicolumn{1}{|l|}{Quantity} & \multicolumn{6}{c|}{$Q^2$ (GeV$^2$)} \\ \hline
        & \multicolumn{1}{c|}{10} & \multicolumn{1}{c|}{$10^2$} & \multicolumn{1}{c|}{800} & \multicolumn{1}{c|}{$10^4$} & \multicolumn{1}{c|}{$10^6$} & \multicolumn{1}{c|}{$10^8$} \\ \hline
        $\Delta u_v$    & 0.784682  & 0.78441   & 0.784066  & 0.783595  & 0.782677  & 0.781737  \\ \hline
        $\Delta d_v$    & -0.396735 & -0.395654 & -0.394768 & -0.393781 & -0.392174 & -0.390752 \\ \hline
        $\Delta\Sigma$  & 0.387947  & 0.388756  & 0.389298  & 0.389814  & 0.390503  & 0.390985  \\ \hline
        $\Delta g$      & 0.3004    & 0.45413   & 0.581295  & 0.725757  & 0.969676  & 1.19606   \\ \hline
        $\Delta\gamma$  & 0.0011181 & 0.00185725 & 0.00253395 & 0.00336763 & 0.00492248 & 0.00652556 \\ \hline
    \end{tabular}
\end{table}

The valence moments \(\Delta u_v\) and \(\Delta d_v\) exhibit a mild but monotonic decrease and increase, respectively, as \(Q^2\) increase. The total quark singlet moment \(\Delta \Sigma = \Delta u_v + \Delta d_v\) increases only slightly, from \(3.8795\times 10^{-1}\) to \(3.9099\times 10^{-1}\), demonstrating remarkable stability. In contrast, the gluon moment \(\Delta g\) increase  substantially enhancement, rising from \(3.0040\times 10^{-1}\) to \(1.1961\), reflecting the strong scale evolution include by the polarized DGLAP kernels. The photon moment \(\Delta \gamma\) also increases monotonically, from \(1.1181\times 10^{-3}\) to \(6.5256\times 10^{-3}\), but remains numerically subdominant. Investigating the \(Q^2\) dependence of the polarized parton distributions and calculation of the first moment of the PPDFs are essential for studying the spin sum rule.
In the standard QCD framework, the proton spin sum rule reads:
	\begin{equation}
    \frac{1}{2} = \frac{1}{2}\Delta\Sigma(Q^2) + \Delta G(Q^2) + L_q(Q^2) + L_g(Q^2),
	\end{equation}
where \(L_q\) and \(L_g\) are the orbital angular momenta of quarks and gluons. When QED corrections are included, the photon behaves as a dynamical parton, and the sum rule generalizes to:
	\begin{equation}
    \frac{1}{2} = \frac{1}{2}\Delta\Sigma(Q^2) + \Delta G(Q^2) + \Delta \gamma(Q^2) + L_q(Q^2) + L_g(Q^2) + L_\gamma(Q^2),
	\end{equation}
where \(\Delta \gamma(Q^2)\)  denotes the first moment of the polarized photon distribution (last row of Table~\ref{table:first_moments}), and \(L_\gamma\) represents the photon orbital angular momentum. The inclusion of \(\Delta \gamma\) is essential to ensure the exact conservation of the axial anomaly structure in the presence of an Abelian gauge field. Although numerically small at moderate scales, its persistent logarithmic growth highlights the necessity of including QED corrections for precision phenomenology at ultra-high \(Q^2\), such as those relevant to the future lepton-hadron colliders.

	\section{Summary and Conclusion}\label{Summary}

	In this work, we have presented a comprehensive calculation of the polarized parton distribution functions (PPDFs) of the proton within the valon model framework, incorporating the QED corrections at $\mathcal{O}(\alpha)$ alongside NLO QCD effects at $\mathcal{O}(\alpha_s^2)$. Our analysis employed the  solutions of the coupled QED$\otimes$QCD DGLAP evolution equations in Mellin $N$-space, following the formalism recently developed by de Florian and Conte~\cite{deFlorian:2023zkc}, and extended it to the physically motivated valon picture of hadron structure.
	
	The key methodological advances of this study can be summarized as follows:
	\begin{itemize}
		\item We implemented the complete set of leading-order polarized QED splitting functions~\cite{deFlorian:2023zkc} within the valon convolution formalism, treating the polarized photon distribution as a radiatively generated component emerging from quark-to-photon splittings inside the valon.
		
		\item The non-perturbative input was entirely determined by the valon helicity distributions $\Delta G_{\text{valon}/p}(y)$, fixed from global fits to $g_1^p(x,Q^2)$ data at a low reference scale~\cite{Arash:2007wn}, with no additional free parameters introduced for the QED sector.
	\end{itemize}
	
	Our numerical results indicate that the relative QED corrections to the PPDFs are found to be at the few-percent level ($1\%$ to $3\%$ for valence quarks in the region $10^{-3} < x < 0.5$), with enhanced effects ($\sim 10\%$) only in the extreme kinematic endpoints where the distributions themselves are strongly suppressed. For the polarized gluon, the correction exhibits a characteristic sign change around $x \sim 0.1$, reflecting the interplay between photon emission from quarks and photon-induced $q\bar{q}$ production. It also shows that the valon model predicts a positive, radiatively generated polarized photon PDF $x\Delta\gamma(x,Q^2)$, peaked at $x \sim 0.1$ at moderate scales and evolving toward smaller $x$ with increasing $Q^2$. Our results are in nice agreement with the phenomenological determinations of Ref.~\cite{deFlorian:2023zkc}, providing a non-trivial cross-check of both approaches despite their fundamentally different treatments of the non-perturbative inputs. One advantage of the valon framework is its ability to provide predictions in kinematic regions that are not accessible to current experiments. We have presented PPDFs and $g_1^p(x,Q^2)$ up to $Q^2 = 10^8~\mathrm{GeV}^2$, demonstrating the expected QCD scaling violations and the gradual stabilization of QED corrections at ultra-high energies. These predictions may serve as valuable benchmarks for future facilities such as the Electron-Ion Collider (EIC) or high-energy lepton-hadron colliders.
  The valon model suggests that the essential dynamics of polarized parton evolution, including QED effects, are captured by the convolution of universal valon distributions with perturbatively evolved partonic clouds.
For future work, we can investigate the behavior of the total orbital angular momentum of partons, including photons, inside the proton. This represents an interesting direction for future investigations of hadron structure.

	\FloatBarrier
	\section*{Acknowledgments}

	The authors acknowledge the Ferdowsi University of Mashhad for the provided facilities to do this project. This work is supported by the Ferdowsi University of Mashhad under grant number 3/65584(1404/10/16).\\
	The authors acknowledge the use of generative AI tools in the preparation of this manuscript. Specifically, AI-based image generation was employed to create the schematic illustration of the valon model presented in Figure 1, and AI-assisted language tools were used for grammatical editing and refinement of the text. The scientific idea, the implementation of the calculations, the generation and analysis of the results, and the interpretation of the findings are entirely the authors' own work. The authors take full responsibility for the accuracy, integrity, and originality of the content presented in this paper.

	
	%

\end{document}